\documentclass[pdflatex,sn-mathphys-num]{sn-jnl}

\usepackage{graphicx}%
\usepackage{multirow}%
\usepackage{amsmath,amssymb,amsfonts}%
\usepackage{amsthm}%
\usepackage[title]{appendix}%
\usepackage{xcolor}%
\usepackage{textcomp}%
\usepackage{manyfoot}%
\usepackage{booktabs}%
\usepackage{algorithm}%
\usepackage{algorithmicx}%
\usepackage{algpseudocode}%
\usepackage{listings}%

\usepackage{tabularx, booktabs, underscore, subcaption}

\theoremstyle{thmstyleone}%
\theoremstyle{thmstyletwo}%

\theoremstyle{thmstylethree}%

\begin{document}

\title[Article Title]{Deployment and Phasing of Heliocentric Planar Flower Constellations}


\author*[1]{\fnm{Jules} \sur{Pénot}}\email{jpenot@mit.edu}

\author*[1]{\fnm{Hamsa} \sur{Balakrishnan}}\email{hamsa@mit.edu}

\affil[1]{\orgdiv{Department of Aeronautics and Astronautics}, \orgname{Massachusetts Institute of Technology}, \orgaddress{\street{77 Massachusetts Avenue}, \city{Cambridge}, \postcode{02139}, \state{Massachusetts}, \country{United States of America}}}


\abstract{\unboldmath In a planar heliocentric flower constellation (FC), the satellites trace a common path in a frame rotating about the Sun. Potential applications include distributed astrophysics observatories, deep-space navigation infrastructure, and interplanetary communications relay networks. In this work, we develop a new parametrization of these constellations based on semi-major axis, eccentricity, number of satellites, deployment fraction, and two integer spacing parameters. For a prescribed change in FC phase, we numerically minimize the $\Delta V$ of a two-burn maneuver subject to bounds on transfer duration. We then formulate a mixed-integer assignment problem to select phasing maneuvers that maximize dry mass per satellite for a batched deployment strategy we call Phasing Deployment. We also develop and analyze three alternative deployment strategies: Apoapsis Deployment, Periapsis Deployment, and Direct Deployment. Using representative launch vehicle and spacecraft propulsion parameters, we compare the four strategies in terms of deployable dry mass per satellite and total deployment time for constellations with semi-major axes spanning the region between the orbits of Mercury and Jupiter. Whenever feasible in the cases examined, Direct Deployment yields a shorter constellation deployment duration than either Apoapsis or Periapsis Deployment. With few launches, Apoapsis or Periapsis Deployment can deliver the greatest dry mass per satellite. With many launches, Phasing Deployment generally delivers the greatest dry mass per satellite because satellites can be released closer in phase to their assigned slots, reducing the required phasing $\Delta V$.}


\maketitle

\newpage
\section*{Notation}

\renewcommand{\arraystretch}{1.09}
\begin{table}[h!]
\centering
\label{tab:notation}
\begin{tabularx}{\textwidth}{@{} l X @{}}
\toprule
Symbol & Description \\ 
\midrule
$a$ & Semi-major axis. \\
$a_\text{E}$ & Earth orbit semi-major axis (1 AU). \\
$a_\text{F}$ & Flower constellation semi-major axis. \\
AD & Apoapsis Deployment. \\
DD & Direct Deployment. \\
$\Delta \phi_\text{F}$ & Flower constellation phase increment for a phase change maneuver. \\
$\Delta \phi_\text{F}^1$ & $\Delta \phi_\text{F}$ of the first satellite deployed by a launch in the Phasing Deployment strategy. \\
$\Delta V$ & Total velocity increment. \\
$e$ & Orbital eccentricity. \\
$e_\text{F}$ & Flower constellation eccentricity. \\
$f$ & Flower constellation fraction occupied. \\
$g_0$ & Standard gravity. \\
$i$ & Orbital inclination measured w.r.t.\ the J2000 ecliptic plane. \\
$I_\text{sp}$ & Specific impulse of the propulsion system used for a maneuver. \\
$K$ & Keplerian orbital-element vector. \\
LME & Scaled log-mean-exp of a distribution. \\
$m^\text{sat}_\text{dry}$ & Dry mass per satellite deployed to a flower constellation. \\
$m_\text{payload}$ & Total payload mass of the launch vehicle. \\
$M$ & Mean anomaly. \\
$M_n^0$ & Initial mean anomaly of satellite $n$. \\
$\mu_\text{sun}$ & Solar gravitational parameter. \\
$\mu_\text{E}$ & Earth gravitational parameter. \\
$N_\text{L}$ & Number of launches used to deploy a flower constellation. \\
$N_M$ & Flower constellation mean anomaly spacing parameter. \\
$N_\omega$ & Flower constellation argument of periapsis spacing parameter. \\
$N_\text{pl}$ & Number of satellites per launch. \\
$N_\text{sats}$ & Number of satellites in a flower constellation. \\
$\Omega$ & Longitude of the ascending node (LAN). \\
$\omega$ & Argument of periapsis (AOP). \\
$\omega_n$ & Argument of periapsis of satellite $n$. \\
PD & Phasing Deployment. \\
PE & Periapsis Deployment. \\
$\phi_\text{F}$ & Flower constellation phase. \\
$R_\text{D}$ & Deployment orbit radius for DD, AD, and PE strategies. \\
$R_\text{E}$ & Earth radius at the equator. \\
$t_\text{deployment}$ & Total flower constellation deployment time, from first launch to final satellite insertion. \\
$T_\text{D}$ & Orbital period of the circular deployment orbit. \\
$T_\text{F}$ & Orbital period of the flower constellation. \\
$\theta$ & True anomaly. \\
$\theta_n^0$ & Initial true anomaly of satellite $n$. \\
$X$ & Heliocentric Cartesian position-velocity state vector. \\
$z_\text{LEO}$ & Launch vehicle upper stage LEO parking orbit altitude. \\
\bottomrule
\end{tabularx}
\end{table}

\clearpage
\section{Introduction}

Over the last several decades, space missions have become increasingly distributed, with formation-flying groups or constellations of smaller spacecraft replacing large, monolithic satellites and probes \cite{selva_distributed_2017}. These distributed space systems offer many advantages over their monolithic counterparts, including increased redundancy \cite{alvarez_constellations_2016}, more frequent measurements for Earth observation missions \cite{fitzgerald_analyzing_2021}, and more scalable Earth and interplanetary communications \cite{burleigh_connectivity_2019}. Such distributed space systems also enable entirely novel classes of missions that would have been infeasible with one or a few spacecraft, such as space-based datacenters \cite{aguera_y_arcas_toward_2026, penot_designing_2026}.

Beyond Earth orbit, distributed satellite constellations and clusters have been proposed around the Sun for a variety of applications, including interplanetary communications networks \cite{penot_orbital_2026, penot_thesis_2026}, distributed gravitational wave observatories such as LISA \cite{martens_trajectory_2021}, and distributed heliophysics observatories \cite{shtofenmakher_heliocentric_2024}. Several mission-planning challenges arise when deploying heliocentric satellite constellations, including the large $\Delta V$s and long transfer durations associated with heliocentric maneuvers, the complexity of deploying several spacecraft from individual launch vehicles, and the changing position of Earth and other planets.

\begin{figure} [h!]
    \centering
    \includegraphics[width=0.6\linewidth]{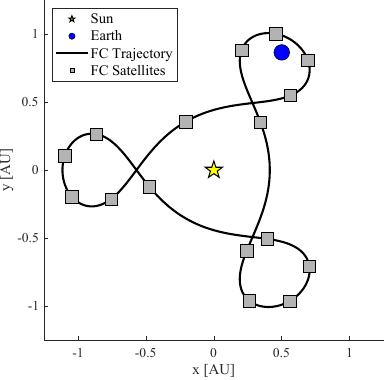}
    \caption{An Earth-synchronized heliocentric flower constellation. The FC track rotates about the Sun with Earth’s orbital period, keeping one of its three petals close to the Earth indefinitely.}
    \label{fig:intro_fig}
\end{figure}

Meanwhile, flower constellations (FCs), a family of satellite constellations originally developed for their repeating ground track in Earth orbit \cite{mortari_flower_2004}, retain interesting properties in a heliocentric setting. For instance, designing a planar, heliocentric flower constellation such that its satellites' relative orbit precesses with the same orbital period as a planetary body can be leveraged in the design of distributed interplanetary relay networks \cite{mortari_synodic_2005, penot_orbital_2026}. We plot an example of such an Earth-synchronized flower constellation in Figure \ref{fig:intro_fig}. However, existing academic literature is sparse on methods for deploying and reconfiguring heliocentric flower constellations.

In this work, we extend previous research on the parametrization, phasing and deployment of heliocentric Mutually Orbiting Groups (MOGs) \cite{penot_heliocentric_2025} to the family of heliocentric, planar flower constellations. We develop a set of flower constellation parameters controlling the position and shape of the FC relative orbit and the position of satellites within the constellation. All subsequent results in this work are derived as a function of, or empirically for a range of, said flower constellation parameters. We minimize the $\Delta V$ of intra-constellation phasing maneuvers and formulate and solve a mixed-integer optimization problem to assign phasing maneuvers to satellites within the Phasing Deployment flower constellation deployment strategy. We also develop and analyze three other FC deployment strategies: Apoapsis Deployment, Periapsis Deployment, and Direct Deployment. For Direct Deployment, we generalize the satellite $\Delta V$ expression previously derived for heliocentric MOGs \cite{penot_heliocentric_2025} to all planar heliocentric FCs satisfying the Direct Deployment feasibility conditions. Finally, we model an entire deployment scenario, with a representative launch vehicle and satellite propulsion systems, to quantitatively compare the dry mass per satellite deployed and the total constellation deployment time, for a range of flower constellations and launch parameters.

With this work, we demonstrate that it is feasible to deploy and reconfigure heliocentric planar flower constellations of varying size and shape, anywhere between the orbits of Mercury and Jupiter, using impulsive propulsion systems. We also find that both the deployed FC satellite mass and the total constellation deployment time are sensitive to the deployment strategy used, the launch parameters, and the flower constellation parameters in question. The methods and results presented in this work quantitatively assess these tradeoffs, enabling mission designers to select the appropriate deployment strategy for their heliocentric flower constellation.

\section{Background and Prior Work}

\subsection{Flower Constellation Theory}

Flower constellations were first explicitly defined by Mortari et al. for Earth-orbit applications such as telecommunications constellations, Earth observation, and global positioning systems \cite{mortari_flower_2004, mortari_flower_2006}. In this Earth-centric frame and application, flower constellations were defined by their number of petals $N_p$, the number of (sidereal) days to repeat their ground track $N_d$, and their number of satellites $N_s$. 

Flower constellation theory was later extended to the heliocentric setting. Namely, two new types of flower constellations were developed to be simultaneously compatible with the orbits of two planets, such as Earth and Mars. ``Synodic'' flower constellations precess around the Sun with a period that is an integer multiple of the two planets' synodic period, while ``relative'' flower constellations are approximately synchronized with both planets' orbital periods. Proposed applications for such heliocentric flower constellations included space network architectures for interplanetary communications, and Solar-system-wide navigation infrastructure for interplanetary missions \cite{mortari_synodic_2005}.

To the best of our knowledge, no prior work addresses the deployment of heliocentric flower constellations for general spacing parameters, despite their potential applications to heliocentric space-based infrastructure. This makes it difficult for mission designers and academics alike to develop high-fidelity heliocentric FC-reliant infrastructure and mission concepts.

\subsection{Mutually Orbiting Group Deployment and Phasing}

Mutually orbiting groups (MOGs) are a type of satellite formation in which all satellites appear to precess around the center of the formation. MOGs have been proposed and deployed in Earth orbit for atmospheric science \cite{fitzgerald_analyzing_2021} and synthetic aperture radar applications \cite{zhang_imaging_2024}. Heliocentric MOGs, meanwhile, are fundamental to the proposals for gravitational-wave-detecting space-based laser interferometers such as LISA \cite{martens_trajectory_2021, xia_orbit_2010} and Taiji \cite{hu_taiji_2017}.

We have conducted prior work on the phasing and deployment of heliocentric planar MOGs, deriving $\Delta V$-optimal phasing maneuvers and developing three distinct deployment strategies. We evaluated the MOG satellite dry mass deployable using each deployment strategy by modeling a full deployment scenario, with a representative launch vehicle and an assumed satellite propulsion performance. We notably demonstrated the feasibility of the deployment and reconfiguration of MOGs of varying eccentricity, centered anywhere in the inner Solar system, and the sensitivity of deployed satellite mass to the chosen MOG deployment strategy \cite{penot_heliocentric_2025}.

Planar heliocentric MOGs form a special case of planar heliocentric FCs. Here we extend the deployment analysis to general FC spacing parameters. Several novel challenges emerge when deploying such flower constellations, including:
\begin{itemize}
    \item The function relating phasing maneuver phase change $\Delta \phi_\text{F}$ to required maneuver $\Delta V$ is typically non-concave for generic FCs. FC deployment procedures that involve FC phasing maneuvers therefore generally involve solving a mixed-integer optimization problem.
    \item Some FC deployment procedures require that the deployment shuttle deploy satellites from an intermediate ``deployment orbit'' of a radius $R_\text{D}$ chosen so that satellites deployed from that shuttle satisfy the intended flower constellation spacing parameters. 
    \item Due to this deployment orbit, the ``Hohmann insertion'' MOG deployment strategy must be split into two distinct FC deployment strategies (inserting at Apoapsis Deployment and Periapsis Deployment), bringing the total number of considered FC deployment strategies to 4.
    \item Half of all flower constellations precess around the Sun in a clockwise direction, making them excluded from the three prograde deployment strategies considered here.
\end{itemize}

\newpage
\section{Dynamical Model and Assumptions} \label{sec:assumptions}

\subsection{Reference Frame and Orbital Representation}

All orbital states and dynamical quantities in this work are expressed in an inertial reference frame oriented with the mean ecliptic and equinox of J2000. The frame origin is fixed at the center of the Sun, and the frame axes remain fixed relative to the J2000 ecliptic plane throughout the analysis.

Orbital elements are defined with respect to this ecliptic plane, and the longitude of the ascending node is measured from the J2000 equinox. We represent spacecraft orbits using classical Keplerian orbital elements propagated under the two-body approximation, as defined in Equation (\ref{eq:Keplerians_definition}).

\begin{equation}
    \label{eq:Keplerians_definition}
    K = [a \ e \ i \ \Omega \ \omega \ \theta]^\top
\end{equation}
where $a$ is the orbit's semi-major axis, $e$ is its eccentricity, $i$ its inclination with respect to the J2000 ecliptic, $\Omega$ its longitude of the ascending node (LAN), $\omega$ its argument of perihelion (AOP), and $\theta$ its true anomaly.

\subsection{Dynamical Model}

In this work, all spacecraft are assumed to be in ballistic two-body orbits around the Sun. We do not model the gravitational effects of celestial bodies other than the Sun, nor do we account for other perturbations such as solar radiation pressure, solar oblateness (J2), or relativistic effects.

Between maneuvers, orbital motion is propagated analytically under the two-body assumption by advancing the mean anomaly linearly in time. To obtain a spacecraft's true anomaly, we solve Kepler’s equation numerically using the Newton–Raphson method.

When Cartesian coordinates are needed, for instance for initializing a Lambert problem, Keplerian orbital elements are converted to Cartesian state vectors using standard transformations \cite{vallado_fundamentals_2013}.

\subsection{Spacecraft and Propulsion Model}

We model each spacecraft as a point mass and neglect attitude dynamics. Propulsive maneuvers are assumed to be impulsive and instantaneous. We relate the $\Delta V$ of a spacecraft's maneuver to its fuel expenditure through the rocket equation, reproduced below.

\begin{equation}
    \label{eq:rocketEquation}
    \Delta V = I_\text{sp} \cdot g_0 \cdot \log(m_0 / m_\text{f})
\end{equation}
where $I_\text{sp}$ is the propulsion system's specific impulse, $g_0 \approx$ 9.81~m/s$^2$ is the standard gravity, and $m_0$ and $m_\text{f}$ are the spacecraft's total mass before and after the burn, respectively.

Spacecraft mass is updated discretely after each impulsive maneuver using the rocket equation. Mass depletion does not affect the orbital dynamics under the two-body assumption, but is used to assess the feasibility of deployment and insertion strategies under the assumed propulsion capabilities.

\section{Planar Flower Constellation Construction and Parametrization} \label{sec:FC_construction}

In this work, we focus on the reconfiguration and deployment of planar heliocentric flower constellations: flower constellations that lie entirely in the plane of the J2000 ecliptic. In such flower constellations, all satellite orbits therefore have an inclination $i =$ 0 and an undefined LAN, $\Omega$, which we set to 0 as well.

For the flower constellation trajectory to rotate as a rigid structure, all satellite orbits must have the same semi-major axis and eccentricity. We can therefore parametrize the flower constellation itself by two parameters, $a_\text{F}$ and $e_\text{F}$, the semi-major axis and eccentricity of all FC satellite orbits. All satellites thus have the same orbital period, $T_\text{F} = 2 \pi \sqrt{a_\text{F}^3/\mu_\text{sun}}$.

Satellites in a planar flower constellation are spaced out in their argument of periapsis $\omega$ and their mean anomaly $M$. We define two integer parameters, $N_\omega$ and $N_M$, that control the size of the $\omega$ and $M$ intervals between consecutive satellites respectively. Without loss of generality, $N_\omega \in \mathbb{Z}^+$ is assumed to be strictly positive, while $N_M \in \mathbb{Z}, N_M \neq 0$. $N_M$ is equivalent to the number of petals $N_p$ in Mortari flower constellation theory, while $N_\omega$ is equivalent to $N_d$, the number of sidereal days between ground track repetitions in Mortari Earth-orbiting flower constellations \cite{mortari_flower_2004}.

Furthermore, if $\gcd(N_\omega,N_M) > 1$, then the relative orbit of the flower constellation (also referred to as the ``FC track'') would repeat itself some integer number of times, reproducing the same flower constellation relative orbit as the $(N_\omega,N_M)/\gcd(N_\omega,N_M)$ parameter set. We will therefore require that $N_\omega$ and $N_M$ be coprime, and reduce any non-coprime $(N_\omega,N_M)$ parameter pair to the coprime parameter pair $(N_\omega,N_M)/\gcd(N_\omega,N_M)$.

We also define $f \in [0,1]$ as the fraction of the full flower constellation to be constructed. $f=$ 1 yields a complete, closed constellation. Finally, let $N_\text{sats}$ be the integer number of satellites deployed in the constellation.

In summary, the initial Keplerian orbital elements of satellite $n$ are:

\begin{equation} \label{eq:satellite_n_Keplerians}
    K_n^0 = 
    \begin{bmatrix}
        a_n \\
        e_n \\
        i_n \\
        \Omega_n \\
        \omega_n \\
        \theta_n^0 \\
    \end{bmatrix}
    = 
    \begin{bmatrix}
        a_\text{F} \\
        e_\text{F} \\
        0 \\
        0 \\
        \omega_n \\
        \theta_n^0 \\
    \end{bmatrix}
\end{equation}
\\
where $\omega_n$ is defined in the equation below:
\begin{equation}
    \label{eq:omega_n_def}
    \omega_n = \omega_1 +  N_\omega \cdot 2\pi f \cdot \frac{(n-1)}{N_\text{sats}}
\end{equation}
\\
while the initial true anomaly $\theta_n^0$ is obtained from the initial mean anomaly $M_n^0$, itself defined as follows:

\begin{equation}
    \label{eq:M_n_def}
    M_n^0 = M_1^0 -N_M \cdot 2\pi f \cdot \frac{(n-1)}{N_\text{sats}}
\end{equation}

The parameters $\omega_1$ and $M_1^0$ set the inertial orientation and initial phasing of the constellation.

\begin{figure}
    \centering
    \includegraphics[width=0.67\linewidth]{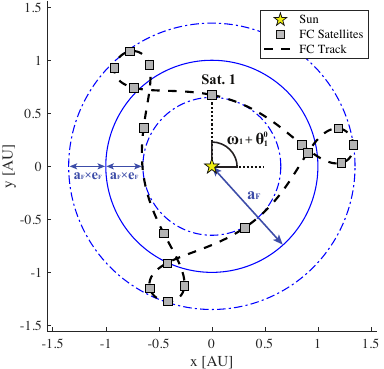}
    \caption{Example planar flower constellation with the following parameter values: $a_\text{F} = $~1~AU, $e_\text{F} = $~0.35, $(N_\omega , N_M) = $~(2,3), $N_\text{sats} =$~17, $f = $~1, $\omega_1 = \pi/3$, and $\theta_1^0 = \pi/6$.}
    \label{fig:exampleFC_param}
\end{figure}

In Figure \ref{fig:exampleFC_param}, we plot an example flower constellation with $(N_\omega , N_M) = $~(2,3), and outline the role of some of the flower constellation parameters in determining the geometry of the flower constellation relative orbit and the initial position of satellite 1. We plot additional FC tracks for a variety of $(N_\omega, N_M)$ in Appendix \ref{sec:FC_outlines_apdx}. Note that $(N_\omega , N_M) = $~(1,1) corresponds to the MOGs examined in our previous work \cite{penot_heliocentric_2025}.

\section{Flower Constellation Phasing Maneuvers}

\subsection{Flower Constellation Phase Definition}

We define the flower constellation phase $\phi_\text{F} \in [0,2\pi)$ of a satellite within a flower constellation as its initial, unwrapped mean anomaly $M^0$ at the reference epoch, divided by the mean anomaly spacing parameter $N_M$ (modulo $2 \pi$). Equivalently, for satellite $n$ as defined by Equations (\ref{eq:omega_n_def}) and (\ref{eq:M_n_def}):

\begin{equation} \label{eq:FC_phase_definition}
    \phi_\text{F} = \mod{(\frac{M_n^0}{N_M}, 2\pi)} = \mod{(\frac{M_1^0}{N_M} - \frac{(\omega_n-\omega_1)}{N_\omega}, 2\pi)}
\end{equation}

Importantly, the phase of a satellite within a flower constellation is fixed in time, assuming no perturbations or maneuvers affect its position within the constellation. Furthermore, the unsigned phase difference between satellites $n$ and $n+1$ in a flower constellation as defined in Section \ref{sec:FC_construction} is $\Delta \phi_\text{F} = 2\pi f/N_\text{sats}$.

\subsection{Problem Statement}

The repositioning of satellites within a flower constellation arises in several operational scenarios, such as:

\begin{itemize}
    \item Reconfiguration of the constellation to allow for the insertion of additional satellites
    \item Reconfiguration of the constellation to mitigate the impact of satellite failures or decommissioning
    \item Flower constellation deployment strategies involving phasing maneuvers
\end{itemize}

We assess the feasibility and propellant cost of such phase-change maneuvers by computing the $\Delta V$ required to change the FC phase of a satellite by some increment $\Delta \phi_\text{F}$ within a flower constellation of given parameters $a_\text{F}$, $e_\text{F}$, $N_\omega$, and $N_M$. Other flower constellation parameters only affect the initial orientation of the FC track ($\omega_1$), the initial phase of the satellites ($M_1^0$) or the number of satellites ($N_\text{sats}$), and not the $\Delta V$ cost of internal phase change maneuvers for a given satellite.

\subsection{Methodology}

Finding $\Delta V$-optimal impulsive maneuvers for flower constellation phase changes is a non-trivial problem because changing the FC phase of a satellite involves jointly changing the argument of periapsis $\omega$ and the mean anomaly $M$ of the satellite's elliptical orbit. It is feasible to first execute a maneuver that changes the argument of periapsis followed by one that changes the orbit's mean-anomaly, but we expect such an approach to be exceptionally expensive in $\Delta V$ and have a long time of flight. Instead, we numerically obtain the fuel-optimal two-burn maneuver that changes both $\omega$ and $M$ simultaneously.

For a given flower constellation and desired FC phase change $\Delta \phi _\text{F}$, the nonlinear optimization problem objective is as follows:
$$ \min_{(t_1,t_2) \in \mathbb{R}_+^2}( \Delta V(t_1,t_2,\Delta \phi_\text{F})) $$
\\
where $t_1$ is the time at which the satellite enters its transfer orbit with a first burn, and $t_2$ is the time at which it arrives at its new position in the constellation, inserting into its final orbit with a second burn. $t_1$ and $t_2$ are bounded above and below by minimum and maximum phasing maneuver durations:
\begin{equation}
    \label{eq:TOF_constraints}
    \Delta t_\text{min} \leq t_2 - t_1 \leq \Delta t_\text{max}
\end{equation}

\begin{algorithm}
\caption{Computing $\Delta V$ from $t_1$, $t_2$, and $\Delta \phi_\text{F}$}
\label{alg:PhaseDVCalc}
{\renewcommand{\baselinestretch}{1.1}\selectfont
\begin{algorithmic}[1]
\Require Maneuver times $t_1$, $t_2$, phase increment $\Delta \phi_\text{F}$; 
        FC parameters $a_\text{F}$, $e_\text{F}$, $N_\omega$, and $N_M$
\Ensure Total $\Delta V$ required
\State $K_1 \gets [a_\text{F}, e_\text{F}, 0, 0, 0, 0]^\top$
\State $K_2 \gets \text{shiftKeplerianWithinFC}(K_1, \Delta \phi_\text{F})$
\State $K_1' \gets \text{propagateTrueAnomaly}(K_1, t_1)$
\State $K_2' \gets \text{propagateTrueAnomaly}(K_2, t_2)$
\State $X_1 \gets \text{Keplerian2Cartesian}(K_1')$
\State $X_2 \gets \text{Keplerian2Cartesian}(K_2')$
\State $R_1 \gets X_1(1\!:\!3)$ \Comment{Starting FC position}
\State $R_2 \gets X_2(1\!:\!3)$ \Comment{Arrival FC position}
\State $\Delta t \gets t_2 - t_1$ \Comment{Maneuver time of flight}
\State $m \gets 0$ \Comment{Number of full revolutions in Lambert solution}
\State $(V_1, V_2) \gets \text{lambert}(R_1, R_2, \Delta t, m, \mu_\text{sun})$
\State $\Delta V_1 \gets \|V_1 - X_1(4\!:\!6)\|$
\State $\Delta V_2 \gets \|V_2 - X_2(4\!:\!6)\|$
\State $\Delta V \gets \Delta V_1 + \Delta V_2$
\end{algorithmic}
} 
\end{algorithm}

To compute the $\Delta V$ for any given ($t_1$, $t_2$, $\Delta \phi_\text{F}$), we employ the procedure described in Algorithm \ref{alg:PhaseDVCalc}, where lambert() is the MATLAB Lambert problem solver developed by Rody Oldenhuis \cite{LambertSolver, izzo_revisiting_2015, gooding_procedure_1990}.

The $\Delta V$ function outlined in Algorithm \ref{alg:PhaseDVCalc} is nonlinear in $t_1$ and $t_2$ and generally non-convex, but it is smooth and well-defined except for near-zero times of flight where the $\Delta V$ diverges. To find the global minimum of $\Delta V(t_1,t_2,\Delta \phi _\text{F})$ with respect to $t_1$, $t_2$, we first discretize $t_1$ and $t_2$ in the interval $[0, 2 \cdot T_\text{F}]$. We select a minimum time of flight $\Delta t_\text{min} = 0.2 \cdot T_\text{F}$ since $\Delta V(t_1,t_2,\Delta \phi _\text{F})$ diverges when $t_2 - t_1$ is small. We use a maximum time of flight, $\Delta t_\text{max} = 2.0 \cdot T_\text{F}$ as a reasonable upper bound on the duration of phasing maneuvers. Longer phasing maneuvers, involving multiple full orbits around the Sun, lead to only marginally lower $\Delta V$s.

We first compute $\Delta V$ from Algorithm \ref{alg:PhaseDVCalc} for all ($t_1$, $t_2$) pairs that comply with the linear constraint summarized in Equation (\ref{eq:TOF_constraints}). We then use the best ($t_1$, $t_2$) as the initial guess for a local, nonlinear programming solver, MATLAB's \textit{fmincon}() \cite{mathworks_fmincon_2024}. \textit{fmincon} returns the local minimum of $\Delta V(t_1,t_2)$ near this initial guess – we found that a grid resolution of 200 samples per orbit was sufficient to reliably identify the optimal solution within the bounds of the considered $(t_1,t_2)$ grid.

\subsection{Results} \label{sec:phasing_results}

The geometry of a flower constellation relative orbit is scaled directly by $a_\text{F}$. Furthermore, orbital velocities within an elliptical orbit of fixed eccentricity are proportional to $1/\sqrt{a_\text{F}}$. Therefore, the $\Delta V$ required to execute an FC phase change maneuver is proportional to $1/\sqrt{a_\text{F}}$ (for fixed $e_\text{F}$, $N_\omega$, $N_M$). The results presented in this subsection are therefore computed for $a_\text{F} = a_\text{E} = $~1~AU, and should be scaled by a factor of $\sqrt{a_\text{E}/a_\text{F}}$ to be adapted to a different flower constellation semi-major axis.

\begin{figure} [h!]
    \centering
    \includegraphics[width=0.8\linewidth]{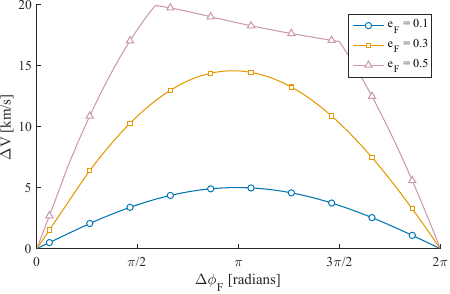}
    \caption{Phasing maneuver $\Delta V$ results as a function of $\Delta \phi_\text{F}$, with $a_\text{F} =$~1~AU and $(N_\omega,N_M) = $~(1,1).}
    \label{fig:Phasing_results_1}
\end{figure}

\begin{figure} [h!]
    \centering
    \includegraphics[width=0.8\linewidth]{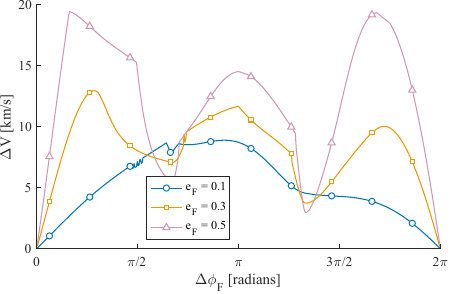}
    \caption{Phasing maneuver $\Delta V$ results as a function of $\Delta \phi_\text{F}$, with $a_\text{F} =$~1~AU and $(N_\omega,N_M) = $~(3,2).}
    \label{fig:Phasing_results_2}
\end{figure}

\begin{figure} [h!]
    \centering
    \includegraphics[width=0.8\linewidth]{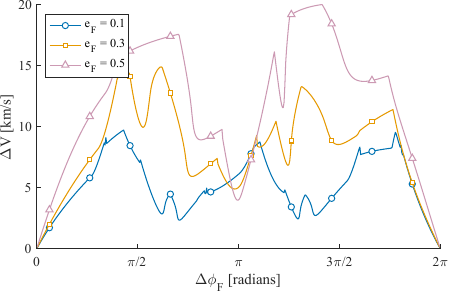}
    \caption{Phasing maneuver $\Delta V$ results as a function of $\Delta \phi_\text{F}$, with $a_\text{F} =$~1~AU and $(N_\omega,N_M) = $~(2,5).}
    \label{fig:Phasing_results_3}
\end{figure}

\begin{figure} [h!]
    \centering
    \includegraphics[width=0.85\linewidth]{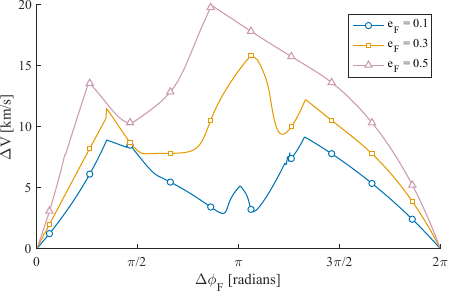}
    \caption{Phasing maneuver $\Delta V$ results as a function of $\Delta \phi_\text{F}$, with $a_\text{F} =$~1~AU and $(N_\omega,N_M) = $~(1,-1).}
    \label{fig:Phasing_results_4}
\end{figure}

We plot the $\Delta V(\Delta \phi_\text{F})$ required to execute an FC phase change of magnitude $\Delta \phi_\text{F}$, for a variety of eccentricities $e_\text{F}$ and FC spacing parameters, in Figures \ref{fig:Phasing_results_1}–\ref{fig:Phasing_results_4}.

As seen in Figure \ref{fig:Phasing_results_1} and discussed in previous work \cite{penot_heliocentric_2025}, the $\Delta V$ profiles of the mutually orbiting group ($(N_\omega,N_M) = $~(1,1) flower constellation) are approximately parabolic and concave. However, that is not the case for other FC parameters. The $\Delta V$ profiles plotted in Figures \ref{fig:Phasing_results_2}–\ref{fig:Phasing_results_4}, while continuous, appear neither convex nor concave. Furthermore, the difference in $\Delta V$ between the peaks and troughs of the $\Delta V(\Delta\phi_\text{F})$ function increases with the flower constellation eccentricity $e_\text{F}$. This complexity of the FC phasing $\Delta V$-cost function makes the assignment of $\Delta\phi_\text{F}$ maneuvers to different satellites within a given reconfiguration or deployment procedure a non-trivial optimization problem, as we will detail in subsequent sections.

Overall, these results show that flower constellation phasing maneuvers, while feasible for all phase increments $\Delta\phi_\text{F} \in [0,2\pi]$, are expensive in $\Delta V$, especially for large FC eccentricities $e_\text{F}$ and small FC semi-major axes. During reconfiguration and deployment procedures, this propellant cost can be mitigated by prioritizing small phasing maneuvers, and exploiting local $\Delta V(\Delta\phi_\text{F})$ minima whenever feasible.

\section{Flower Constellation Deployment Strategies} \label{sec:deployment_strategies}

\subsection{Problem Statement}

The study of the orbital insertion of satellites into planar, heliocentric flower constellations is critical to establishing the feasibility of their construction. In this section, we propose and analyze four deployment strategies for inserting satellites into a flower constellation of parameters $a_\text{F}$, $e_\text{F}$, $N_\omega$, $N_M$, $f$, and total number of satellites $N_\text{sats}$, using some integer number of launches $N_\text{L}$. 

For each deployment strategy, the $N_\text{sats} = N_\text{pl} \cdot N_\text{L}$ satellites are deployed with $N_\text{L}$ launches, where $N_\text{pl}$ is the integer number of satellites deployed per launch. The four proposed deployment strategies differ in how each launched ``shuttle'' deploys its $N_\text{pl}$ satellites into their final flower constellation orbits.

\subsection{Phasing Deployment}

\subsubsection{Deployment Procedure}

\begin{figure} [h!]
    \centering
    \includegraphics[width=0.99\linewidth]{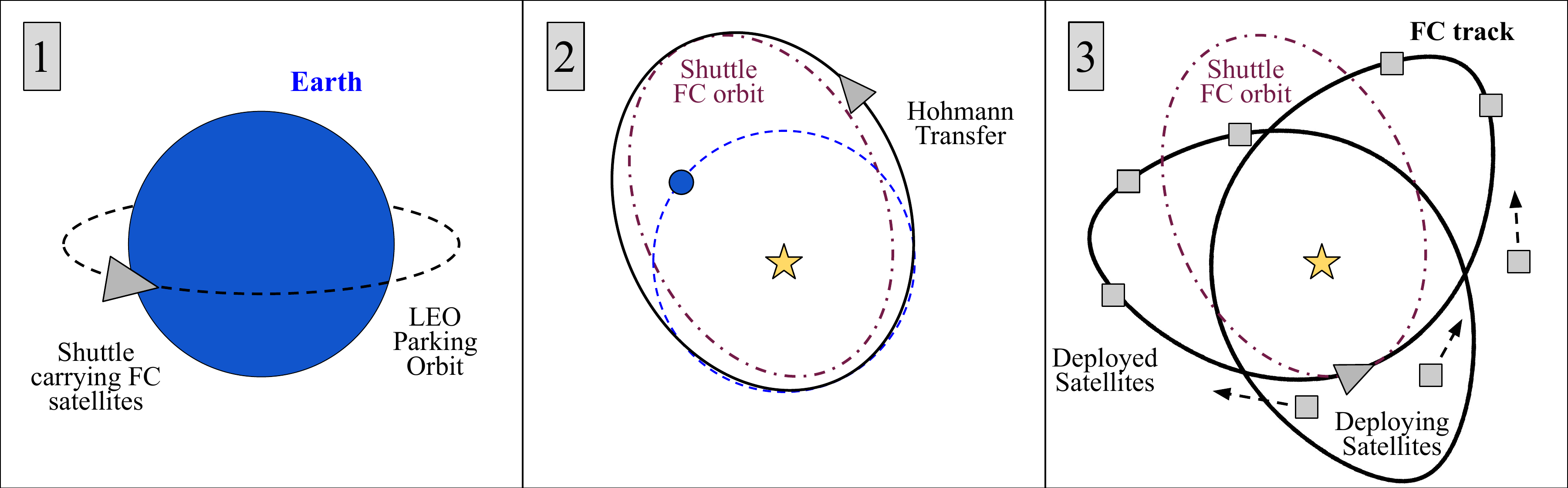}
    \caption{Diagram illustrating the 3 phases of each of the $N_\text{L}$ shuttle deployment sequences of the Phasing Deployment strategy. Once the shuttle is inserted into the constellation, satellites execute phasing maneuvers to reach their assigned final FC orbits.}
    \label{fig:PD_deployment_diagram}
\end{figure}

In Phasing Deployment, satellites execute phasing maneuvers to reach their final FC orbits. For each of the $N_\text{L}$ launches, the deployment procedure is summarized below, and illustrated in Figure \ref{fig:PD_deployment_diagram}.

\begin{enumerate}
    \item $N_\text{pl}$ satellites launch to a LEO parking orbit, stowed in the payload bay of a launch vehicle. The launch vehicle upper stage (``shuttle'') is refueled in LEO.
    \item The shuttle executes burns to exit LEO and carry out a Hohmann transfer to an elliptical orbit of semi-major axis $a_\text{F}$ and eccentricity $e_\text{F}$ around the Sun: the shuttle is thereafter itself in the flower constellation.
    \item From the shuttle's position in the FC, the satellites fan out, changing their FC phase $\phi_\text{F}$ to insert into their final constellation orbits.
\end{enumerate}

In the Phasing Deployment strategy, some satellites will have a larger insertion $\Delta V$ than others. We assume that the mass of the structure of the FC satellites' propellant tanks is small compared to the total wet mass of the satellites. We assign all satellites the same dry mass and size their propellant loads for their individual insertion maneuvers. The satellites having identical dry masses is consistent with most Solar-orbiting flower constellation use cases, such as interplanetary communications constellations and astrophysics experiments, because such applications use constellations of identical satellites. 

For a total shuttle payload mass of $m_\text{payload}$, we have:

\begin{equation}
\label{eq:mass_per_sat_PD}
    m^\text{sat}_\text{dry} = \frac{m_\text{payload}}{\sum_{n=1}^{N_\text{pl}}\big(\exp[\Delta V_\text{n}/(I_\text{sp}g_0)]\big)}
\end{equation}
\noindent
where $m^\text{sat}_\text{dry}$ is the dry mass per satellite delivered into each final FC orbit for a given set of insertion $\Delta V_\text{n}$s.

The exponential relationship between $\Delta V_\text{n}$ and the corresponding fuel expense of each term of the sum in Equation (\ref{eq:mass_per_sat_PD}) is derived from the rocket equation. Consider the log-mean-exp average (LME) of the satellite $\Delta V$ assignments defined below:

\begin{equation} \label{eq:LME_definition}
    \text{LME}(\Delta Vs) = I_\text{sp}g_0 \cdot  \log(\frac{1}{N_\text{pl}} \sum_{n=1}^{N_\text{pl}}e^{\Delta V_n/(I_\text{sp}g_0)})
\end{equation}

The LME of the satellite $\Delta V$s is the average that, when substituted for each $\Delta V_n$ in Equation (\ref{eq:mass_per_sat_PD}), preserves the final satellite dry mass $m_\text{dry}^\text{sat}$. We will therefore use the LME of the satellite phasing insertion $\Delta V$s as a figure of merit to minimize when optimizing the Phasing Deployment of a given flower constellation. 

\subsubsection[Shuttle DV and Total Deployment Time Bounds]{Shuttle $\Delta V$ and Total Deployment Time Bounds}

The $\Delta V$ expenditure of the shuttle for the Phasing Deployment strategy ($\Delta V_\text{PD}^\text{shuttle}$) is that of a Hohmann transfer from the Earth's circular orbit of radius $a_\text{E}=1~\text{AU}$, to the $a_\text{F}$, $e_\text{F}$ elliptical flower constellation orbit from which it deploys its satellites. We also account for the first burn of the Hohmann transfer coinciding with the burn to attain the escape velocity necessary to exit the Earth's gravitational influence. We obtain the following analytical expression for $\Delta V_\text{PD}^\text{shuttle}$ \cite{penot_orbital_2026}:

\begin{equation} \label{eq:DV_PD_shuttle}
    \Delta V_\text{PD}^\text{shuttle} = \sqrt{\Delta V_1^2+\frac{2 \mu_\text{E}}{R_\text{E}+z_\text{LEO}}} - \sqrt{\frac{\mu_\text{E}}{R_\text{E}+z_\text{LEO}}} + \|\Delta V_2\|
\end{equation}
\\
where $\mu_\text{E}$ is the Earth's gravitational parameter, $R_\text{E}$ is the Earth's radius, $z_\text{LEO} = $~200~km is the altitude of the parking orbit, and $\Delta V_1$ and $\Delta V_2$ are the $\Delta V \text{s}$ associated with the first and second burns of the launch vehicle's Hohmann transfer, respectively. $\Delta V_1$ is the required hyperbolic excess speed relative to Earth, and the first burn of the Hohmann transfer is included in the shuttle's Earth escape burn.

Two options exist for Hohmann transfers from a circular orbit to an elliptical orbit: a transfer that arrives at the elliptical orbit's apoapsis, and one that arrives at its periapsis. Let $a_\text{E} = 1\text{ AU}$ be the radius of Earth's orbit around the Sun. The $\Delta V_1$ and $\Delta V_2$ of Hohmann transfers to the flower constellation's apoapsis and periapsis are presented in the equations below:

\begin{equation}
    \label{eq:DV1a_PD_shuttle}
    \Delta V_1^\text{a} = \sqrt{\frac{\mu_\text{sun}}{a_\text{E}}} \left| \sqrt{\frac{2a_\text{F}(1+e_\text{F})}{a_\text{E} + a_\text{F}(1+e_\text{F})}} - 1 \right|
\end{equation}

\begin{equation}
    \label{eq:DV2a_PD_shuttle}
    \Delta V_2^\text{a} = \sqrt{\frac{\mu_\text{sun}}{a_\text{F}}} \cdot \left| \sqrt{\frac{2}{1+e_\text{F}} - \frac{2}{a_\text{E}/a_\text{F} + 1+e_\text{F}}} - \sqrt{\frac{2}{1+e_\text{F}} - 1} \right|
\end{equation}

\begin{equation}
    \label{eq:DV1p_PD_shuttle}
    \Delta V_1^\text{p} = \sqrt{\frac{\mu_\text{sun}}{a_\text{E}}} \left| \sqrt{\frac{2a_\text{F}(1-e_\text{F})}{a_\text{E} + a_\text{F}(1-e_\text{F})}} - 1 \right|
\end{equation}

\begin{equation}
    \label{eq:DV2p_PD_shuttle}
    \Delta V_2^\text{p} = \sqrt{\frac{\mu_\text{sun}}{a_\text{F}}} \cdot \left| \sqrt{\frac{2}{1-e_\text{F}} - \frac{2}{a_\text{E}/a_\text{F} + 1-e_\text{F}}} - \sqrt{\frac{2}{1-e_\text{F}} - 1} \right|
\end{equation}

We evaluate the total shuttle $\Delta V$ from Equation (\ref{eq:DV_PD_shuttle}) for both arrival options, using Equations (\ref{eq:DV1a_PD_shuttle}) and (\ref{eq:DV2a_PD_shuttle}) for apoapsis arrival and Equations (\ref{eq:DV1p_PD_shuttle}) and (\ref{eq:DV2p_PD_shuttle}) for periapsis arrival. We select the transfer with the lower total shuttle $\Delta V$ and use its arrival radius in Equation (\ref{eq:shuttle_transfer_duration_PD}).

The shuttle's time of flight is half the orbital period of the selected transfer ellipse. Let $r_\text{arr}$ denote the heliocentric radius at insertion, equal to $a_\text{F}(1+e_\text{F})$ for arrival at apoapsis and $a_\text{F}(1-e_\text{F})$ for arrival at periapsis. We then obtain:
\begin{equation}
    \label{eq:shuttle_transfer_duration_PD}
    t_\text{transfer}^\text{shuttle} = \pi \sqrt{\frac{(a_\text{E} + r_\text{arr})^3}{8\mu_\text{sun}}}
\end{equation}

Following each shuttle transfer, the satellite phasing procedure has a maximum duration of $2\cdot T_\text{F}$, according to the constraints described in Equation (\ref{eq:TOF_constraints}). Furthermore, the $N_\text{L}$ separate satellite deployments launch over at most a time period of $f \cdot T_\text{F}$ for the shuttles to insert at the correct deployment locations within the flower constellation. Finally, there may be a delay of up to one FC orbital period ($T_\text{F}$) between the shuttle's insertion into the FC, and the start of the first satellite phasing maneuver. We thus obtain the following upper bound on the total flower constellation deployment time using the Phasing Deployment strategy:

\begin{equation} \label{eq:PD_TOD_upperbound}
    t_\text{deployment}^\text{PD} \leq  t_\text{transfer}^\text{shuttle} + (3+f) \cdot T_\text{F}
\end{equation}

\subsubsection{Tiling Problem Formulation and Assumptions}

As described in Section \ref{sec:phasing_results}, most flower constellations give rise to continuous but non-concave $\Delta V(\Delta\phi_\text{F})$ functions. Finding the phase-increment assignment that minimizes LME$(\Delta V_\text{n})$ is a non-trivial optimization problem. This is further complicated by the fact that satellites deploy from different shuttles, which may themselves be inserted into different points in the flower constellation.

In this work, we make the following simplifying assumption to reduce the dimensionality of the $\Delta\phi_\text{F}$ assignment problem through symmetry: each shuttle must have an identical set of $\Delta\phi_\text{F}$ associated with its satellites. Under this assumption, we do not independently vary the phasing increment assignments of each set of satellites being deployed, instead selecting the set of $\Delta\phi_\text{F}$ that, when assigned to every shuttle, meets the following criteria:
\begin{enumerate}
    \item Exactly deploys the entire flower constellation of fraction $f$ and number of satellites $N_\text{sats}$.
    \item Minimizes the log-mean-exp $\Delta V$ assigned to the deployed satellites. This maximizes deployed satellite dry mass as per Equation (\ref{eq:mass_per_sat_PD}).
\end{enumerate}

We can reformulate the first criterion as a tiling problem. The flower constellation is essentially a set of $N_\text{sats}$ evenly spaced $\phi_\text{F}$ values, a grid with spacing $2\pi f /N_\text{sats}$. Each shuttle's satellites are assigned the same set of $\Delta\phi_\text{F}$ values, so that ``pattern'' of $\Delta\phi_\text{F}$ must be able to exactly cover the grid of $\phi_\text{F}$ values with $N_\text{L}$ translated copies (representing the $N_\text{L}$ different shuttles). Finally, since $f$ can be less than 1, we do not allow for patterns to wrap around to the start of the grid.

\subsubsection{Methodology} \label{sec:phasing_deployment_methodology}

To solve the $\Delta\phi_\text{F}$ tiling problem, we must construct valid $\Delta\phi_\text{F}$ patterns that can exactly tile the $N_\text{sats}$-element grid with $N_\text{L}$ translated copies. 

\begin{figure} [h!]
    \centering
    \includegraphics[width=0.85\linewidth]{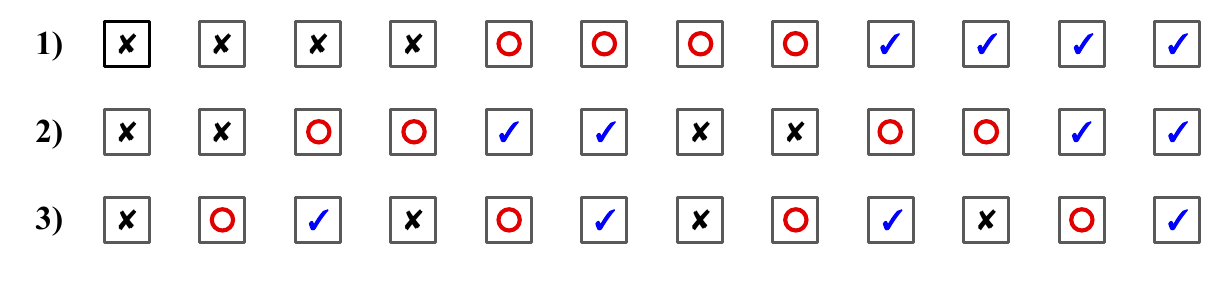}
    \caption{All valid tilings for $N_\text{sats} = $~12, $N_\text{L}=$~3, and $N_\text{pl}=$~4. Each row represents a different valid tiling. Each symbol type corresponds to a different copy of the base pattern.}
    \label{fig:example_tilings}
\end{figure}

We plot all valid tilings in Figure \ref{fig:example_tilings} for example $N_\text{sats}$, $N_\text{L}$, and $N_\text{pl}$ values. The first and third patterns are the fundamental valid patterns, valid for any pair of $(N_\text{L},N_\text{pl})$ values: a single group of $N_\text{pl}$ satellites, and placing satellites at every $N_\text{L}$th slot. Finally, the second tiling emerges from $N_\text{pl}=$~4 not being prime: the factor of 2 provides the opportunity for the 4 satellites of one launch to be split into 2 groups of 2.

Algorithm~\ref{alg:recursive_pattern_search} includes the single-group and even-interval patterns for every pair $(N_\text{L},N_\text{pl})$. For each composite parameter, we consider every distinct prime divisor $p$, solve the reduced problem obtained by dividing that parameter by $p$, and apply the two corresponding expansion rules to each returned pattern. This procedure enumerates every pattern obtainable from the fundamental patterns by these rules. We have not established that every valid tiling admits such a construction.

Let $P_\text{valid}$ be a binary matrix with $N_\text{sats}$ columns, with each row representing a different valid pattern. On a given row, the $1$ entries represent the constellation slots occupied by a single instance of that valid pattern. By convention, we impose that the first slot of every pattern be filled. As an example, we provide the $P_\text{valid}$ matrix for $(N_\text{L}, N_\text{pl})=(3,4)$, corresponding to the tilings represented in Figure \ref{fig:example_tilings}, in the equation below:

\begin{equation} \label{eq:Pvalid_matrix_example}
    P_\text{valid} = 
    \begin{bmatrix}
        \ 1 \ 1 \ 1 \ 1 \ 0 \ 0 \ 0 \ 0 \ 0 \ 0 \ 0 \ 0 \ \\
        \ 1 \ 1 \ 0 \ 0 \ 0 \ 0 \ 1 \ 1 \ 0 \ 0 \ 0 \ 0 \ \\
        \ 1 \ 0 \ 0 \ 1 \ 0 \ 0 \ 1 \ 0 \ 0 \ 1 \ 0 \ 0 \ \\
    \end{bmatrix}
\end{equation}

\begin{algorithm}[h!]
\caption{Recursive construction of valid deployment patterns $P_\text{valid}$}
\label{alg:recursive_pattern_search}
{\renewcommand{\baselinestretch}{1.1}\selectfont
\begin{algorithmic}[1]
\Function{FindValidPatterns}{$N_\text{L}, N_\text{pl}$}
\Require Number of launches $N_\text{L}$, number of satellites per launch $N_\text{pl}$
\Ensure $P_\text{valid}$
\State $P_\text{valid} \gets [\,]$
\State $N_\text{sats} \gets N_\text{L} \times N_\text{pl}$
\vspace{2mm}

\For{each distinct prime divisor $p$ of $N_\text{L}$ with $p < N_\text{L}$}
    \State $P_\text{valid}^\text{recursive} \gets
        \Call{FindValidPatterns}{N_\text{L}/p, N_\text{pl}}$
        \Comment{$N_\text{sats}/p$ slots, $N_\text{pl}$ satellites per row}
    \State $P_\text{valid}^1 \gets P_\text{valid}^\text{recursive}$
        padded on the right with zeros to width $N_\text{sats}$
    \State $P_\text{valid}^2 \gets P_\text{valid}^\text{recursive}$
        with $p-1$ zero columns inserted after each column
    \State $P_\text{valid}$.append($P_\text{valid}^1$, $P_\text{valid}^2$)
\EndFor
\vspace{2mm}

\For{each distinct prime divisor $p$ of $N_\text{pl}$ with $p < N_\text{pl}$}
    \State $P_\text{valid}^\text{recursive} \gets
        \Call{FindValidPatterns}{N_\text{L}, N_\text{pl}/p}$
        \Comment{$N_\text{sats}/p$ slots, $N_\text{pl}/p$ satellites per row}
    \State $P_\text{valid}^3 \gets p$ copies of
        $P_\text{valid}^\text{recursive}$ concatenated horizontally
    \State $P_\text{valid}^4 \gets P_\text{valid}^\text{recursive}$
        with each column repeated $p$ consecutive times
    \State $P_\text{valid}$.append($P_\text{valid}^3$, $P_\text{valid}^4$)
\EndFor
\vspace{2mm}

\State $P_\text{fundamental}^\text{single group} \gets$
    row vector with $N_\text{pl}$ ones followed by
    $N_\text{sats}-N_\text{pl}$ zeros
\State $P_\text{fundamental}^\text{even intervals} \gets$
    row vector of length $N_\text{sats}$ with a one in the first
    slot and every $N_\text{L}$ slots thereafter, and zeros elsewhere
\State $P_\text{valid}$.append($P_\text{fundamental}^\text{single group}$,
    $P_\text{fundamental}^\text{even intervals}$)
\State $P_\text{valid} \gets \Call{UniqueRows}{P_\text{valid}}$
\State \Return $P_\text{valid}$
\EndFunction
\end{algorithmic}
}
\end{algorithm}

For each row $\vec{P}$ of $P_\text{valid}$ and base phase offset $\Delta\phi_F^1$ of the first deployed satellite, we compute the phase-offset vector $\Delta\vec{\phi}_F(\vec{P},\Delta\phi_F^1)$. Let $i_1<...<i_{N_\text{pl}}$ be the indices of $\vec{P}$'s non-zero entries. Then

\begin{equation} \label{eq:P_to_phaseOffsets}
    \Delta\phi_\text{F}^j = \Delta \phi_\text{F}^1 + 2 \pi f \cdot  \Big( \frac{i_j-1}{N_\text{sats}} \Big)
\end{equation}

For each pattern $\vec{P}$, we solve the phase-offset
optimization problem
$$
\min_{\Delta\phi_\text{F}^1 \in [0,2\pi]}
\operatorname{LME}\!\left(
    \Delta V\!\left(\vec{\Delta\phi}_\text{F}
    (\vec{P},\Delta\phi_\text{F}^1)\right)
\right)
$$
using a grid search followed by local refinement with MATLAB's
\texttt{fminunc}. We retain the pattern $\vec{P}_\text{opt}$ and
corresponding phase offset that yield the lowest objective value found
across all patterns in $P_\text{valid}$.

We plot an example solution along with the corresponding $\Delta V(\Delta \phi_\text{F})$ and LME$(\Delta V(\vec{\Delta\phi_\text{F}}(\vec{P}, \Delta \phi_\text{F}^1)))$ curves in Appendix \ref{sec:Phasing_deployment_sols_apdx}.

\subsubsection[Satellite Phasing DV Results]{Satellite Phasing $\Delta V$ Results}

\begin{figure} [h!]
    \centering
    \includegraphics[width=0.65\linewidth]{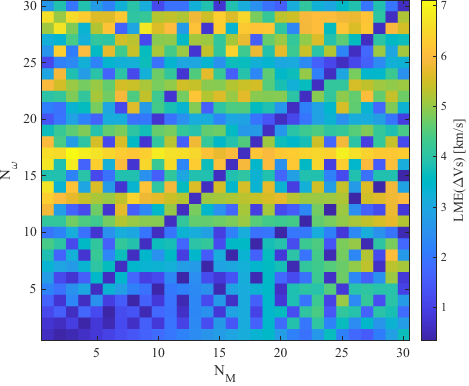}
    \caption{Log-mean-exp satellite insertion $\Delta V$, LME$(\Delta V_\text{n}^\text{sat})$, for the Phasing Deployment strategy, for a range of FC spacing parameters $(N_\omega, N_M)$. These results were obtained with $a_\text{F} =$~1~AU, $e_\text{F}=$~0.3, $N_\text{L} =$~20, $N_\text{pl}=$~5, $f=$~1, and satellite $I_\text{sp}=$~300~s.}
    \label{fig:PD_SatDVs_NwND_grid}
\end{figure}

\begin{figure} [h!]
    \centering
    \includegraphics[width=0.665\linewidth]{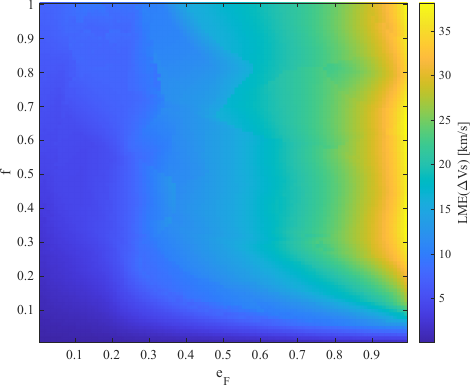}
    \caption{Log-mean-exp satellite insertion $\Delta V$, LME$(\Delta V_\text{n}^\text{sat})$, for the Phasing Deployment strategy, for a range of flower eccentricities $e_\text{F}$ and FC fractions $f$. These results were obtained with $(N_\omega, N_M)=(3,2)$, $a_\text{F} =$~1~AU, $N_\text{L} =$~1, $N_\text{pl}=$~5, and satellite $I_\text{sp}=$~300~s.}
    \label{fig:PD_SatDVs_eFvsf}
\end{figure}

We plot some representative satellite Phasing Deployment $\Delta V$ results in Figure \ref{fig:PD_SatDVs_NwND_grid} and Figure \ref{fig:PD_SatDVs_eFvsf}. In Figure \ref{fig:PD_SatDVs_NwND_grid}, we see that for fixed FC parameters $a_\text{F}$, $e_\text{F}$, and $f$, and fixed launch parameters $N_\text{L}$ and $N_\text{pl}$, smaller values of $N_\omega$ and $N_M$ typically lead to a smaller LME satellite insertion $\Delta V$. Furthermore, lines of identical insertion $\Delta V$ appear along integer multiples of other $(N_\omega, N_M)$ pairs (e.g. where $N_\omega = N_M$, $N_\omega = 2 \cdot N_M$, $2 \cdot N_\omega = N_M$). This phenomenon is due to unique flower constellations only being generated by coprime $(N_\omega, N_M)$ pairs. 

In Figure \ref{fig:PD_SatDVs_eFvsf}, we plot the LME satellite insertion $\Delta V$ for Phasing Deployment for a range of FC eccentricities and FC fractions, with $N_\text{L} = 1$. As expected, a larger flower eccentricity $e_\text{F}$ corresponds to larger phasing $\Delta V$s and therefore to a larger LME$(\Delta V_\text{n}^\text{sat})$. Similarly, increasing $f$ typically increases insertion $\Delta V$ as some satellites must execute more expensive phase changes than if only a smaller portion of the FC needed to be deployed by each launch. However, LME$(\Delta V_\text{n}^\text{sat})$ doesn't appear to vary monotonically with either parameter. This variability stems from the non-concavity of the phasing maneuver $\Delta V$ function with respect to $\Delta \phi_\text{F}$ (as seen in Figure \ref{fig:Phasing_results_2} for $(N_\omega, N_M)=(3,2)$), and the LME function's sensitivity to the worst-case satellite $\Delta V$, itself varying significantly with $e_\text{F}$ and $f$.

\subsection{Apoapsis Deployment}

\subsubsection{Deployment Procedure}

\begin{figure} [h!]
    \centering
    \includegraphics[width=0.99\linewidth]{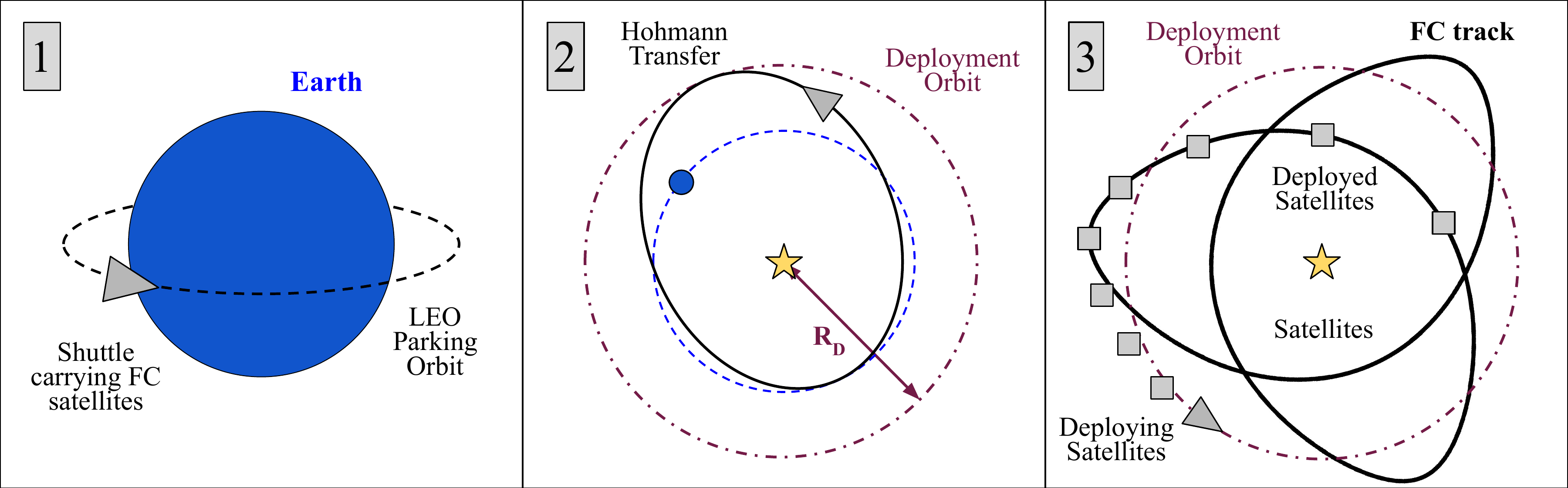}
    \caption{Diagram illustrating the 3 phases of each of the $N_\text{L}$ shuttle deployment sequences of the Apoapsis Deployment strategy. To insert into their final FC orbits, each satellite, in turn, executes a Hohmann transfer from the circular deployment orbit to the aphelion of their final FC orbit.}
    \label{fig:AD_deployment_diagram}
\end{figure}

In the Apoapsis Deployment strategy, each satellite executes an identical Hohmann transfer from the shuttle's deployment orbit to the apoapsis of its final FC orbit. For each of the $N_\text{L}$ launches, the deployment procedure is summarized below, and represented in Figure \ref{fig:AD_deployment_diagram}.
\begin{enumerate}
    \item $N_\text{pl}$ satellites launch to a LEO parking orbit, stowed in the payload bay of a launch vehicle. The launch vehicle upper stage (``shuttle'') is refueled in LEO.
    \item The shuttle executes burns to exit LEO and carry out a Hohmann transfer to a circular deployment orbit of radius $R_\text{D}$ around the Sun.
    \item From the circular deployment orbit, at regular time intervals each satellite executes a Hohmann transfer to the aphelion of its final elliptical FC orbit.
\end{enumerate}

The radius of the circular deployment orbit, $R_\text{D}$, is determined by the ratio of the FC's $\omega$ and $M$ spacing parameters. A smaller deployment radius than the flower constellation semi-major axis $a_\text{F}$ would cause subsequent satellites to have a larger change in argument of periapsis (from the shuttle's movement in its orbit around the Sun) than change in mean anomaly (from the passage of time between satellite deployments). We present an equation for $R_\text{D}$ below:

\begin{equation} \label{eq:R_D}
    R_\text{D} = a_\text{F} \cdot (\frac{N_M}{N_\omega})^\frac{2}{3}
\end{equation}

For negative $N_M$ values, this procedure would require a retrograde shuttle deployment orbit, contrary to the direction of Earth's orbit as well as that of the flower constellation satellites' final orbits. These orbital direction reversals would lead to prohibitively expensive shuttle and satellite deployment $\Delta V$ requirements, so we restrict our analysis of the Apoapsis Deployment procedure to flower constellations with a positive $N_M$ parameter.

\subsubsection[DV Analytical Expression]{$\Delta V$ Analytical Expression}

Because all shuttle and satellite transfers are Hohmann transfers, for this deployment strategy we can express the shuttle and satellite deployment $\Delta V$s analytically. 

The shuttle executes a Hohmann transfer from the Earth's orbit around the Sun to the circular deployment orbit of radius $R_\text{D}$. Incorporating the Earth exit velocity burn from the shuttle's 200~km parking orbit as we have done previously, we obtain the following expression for the shuttle's total $\Delta V$ expenditure, $\Delta V_\text{AD}^\text{shuttle}$ \cite{penot_orbital_2026}:

\begin{equation} \label{eq:shuttle_DV_apoapsis_deployment}
    \Delta V_\text{AD}^\text{shuttle} = \sqrt{(\Delta V_1)^2+\frac{2 \mu_\text{E}}{R_\text{E}+z_\text{LEO}}} - \sqrt{\frac{\mu_\text{E}}{R_\text{E}+z_\text{LEO}}} + \|\Delta V_2\|
\end{equation}
where $\mu_\text{E}$ is the Earth's gravitational parameter, $R_\text{E}$ is the Earth's radius, $z_\text{LEO} = $~200~km is the altitude of the parking orbit, and $\Delta V_1$ and $\Delta V_2$ are the $\Delta V \text{s}$ associated with the first and second burn of the launch vehicle upper stage's Hohmann transfer, respectively, presented in Equations (\ref{eq:DV1_AD_shuttle}) and (\ref{eq:DV2_AD_shuttle}) below:

\begin{equation}
    \label{eq:DV1_AD_shuttle}
    \Delta V_1= \sqrt{\frac{\mu_\text{sun}}{a_\text{E}}} (\sqrt{\frac{2R_\text{D}}{R_\text{D}+a_\text{E}}}-1)
\end{equation}

\begin{equation}
    \label{eq:DV2_AD_shuttle}
    \Delta V_2 = \sqrt{\frac{\mu_\text{sun}}{R_\text{D}}} (1-\sqrt{\frac{2 a_\text{E}}{R_\text{D}+a_\text{E}}})
\end{equation}
where $a_\text{E}=1 \text{ AU}$ and $R_\text{D}$ is the deployment orbit radius, as defined in Equation (\ref{eq:R_D}).

We proceed similarly for the deployment $\Delta V$ of the satellites. Each satellite must expend a deployment $\Delta V_\text{AD}^\text{sat}$ to execute a Hohmann transfer from the circular deployment orbit to the aphelion of their final elliptical flower constellation orbit:

\begin{equation}
\begin{aligned} \label{eq:sat_DV_apoapsis_deployment} 
    \Delta V_\text{AD}^\text{sat} &= \| \sqrt{\frac{\mu_\text{sun}}{R_\text{D}}} \cdot \bigg(\sqrt{\frac{2 a_\text{F}(1+e_\text{F})}{R_\text{D}+a_\text{F}(1+e_\text{F})}}-1 \bigg) \| \ + \\
    & \| \sqrt{\frac{\mu_\text{sun}}{a_\text{F}}} \cdot \bigg(\sqrt{\frac{2}{1+e_\text{F}}-\frac{2a_\text{F}}{R_\text{D}+a_\text{F}(1+e_\text{F})}} - \sqrt{\frac{2}{1+e_\text{F}} -1} \bigg) \|
\end{aligned}
\end{equation}

\subsubsection{Deployment Time Analytical Expression}

The shuttle orbits the Sun $N_\text{orbits} = f \cdot N_\omega/N_\text{L}$ times while deploying $N_\text{pl}$ satellites at regular intervals, so the time interval between subsequent satellite deployments ($\Delta t_\text{between}^\text{satellites}$) is given by the following equation:
\begin{equation} \label{eq:interval_between_sat_deployments}
    \Delta t_\text{between}^\text{satellites}  = \frac{f \cdot N_\omega}{N_\text{L} N_\text{pl}} T_\text{D} = \frac{f \cdot N_\omega}{N_\text{sats}} \cdot 2 \pi \sqrt{\frac{R_\text{D}^3}{\mu_\text{sun}}}
\end{equation}

Since all spacecraft maneuvers are Hohmann transfers, we obtain the following closed-form expression for the total deployment time of a flower constellation, $t_\text{deployment}^\text{AD}$, using the Apoapsis Deployment strategy:

\begin{equation} \label{eq:AD_TOD}
    t_\text{deployment}^\text{AD} = t_\text{transfer}^\text{shuttle} + \Delta t_\text{between}^\text{satellites} \cdot (N_\text{sats}-1) + t_\text{transfer}^\text{satellite}
\end{equation}
\\
where $\Delta t_\text{between}^\text{satellites}$ is as defined previously in Equation (\ref{eq:interval_between_sat_deployments}), and the shuttle and satellite transfer orbit durations, $t_\text{transfer}^\text{shuttle}$ and $t_\text{transfer}^\text{satellite}$ , are presented below in Equation (\ref{eq:shuttle_transfer_duration_AD}) and Equation (\ref{eq:sat_transfer_duration_AD}) respectively:

\begin{equation} \label{eq:shuttle_transfer_duration_AD}
    t_\text{transfer}^\text{shuttle} = \pi \sqrt{\frac{\big((R_\text{D}+a_\text{E})/2\big)^3}{\mu_\text{sun}}} = \pi \sqrt{\frac{\big(\frac{a_\text{F}}{2}((N_M/N_\omega)^{2/3}+a_\text{E}/a_\text{F}))\big)^3}{\mu_\text{sun}}}
\end{equation}

\begin{equation} \label{eq:sat_transfer_duration_AD}
    t_\text{transfer}^\text{satellite} = \pi \sqrt{\frac{\big((R_\text{D}+a_\text{F}(1+e_\text{F}))/2\big)^3}{\mu_\text{sun}}} = \pi \sqrt{\frac{\big(\frac{a_\text{F}}{2}((N_M/N_\omega)^{2/3}+1+e_\text{F})\big)^3}{\mu_\text{sun}}}
\end{equation}

\subsection{Periapsis Deployment}

\subsubsection{Deployment Procedure}

We develop a third deployment strategy, Periapsis Deployment. This deployment strategy is nearly identical to the Apoapsis Deployment strategy, except that each satellite executes a Hohmann transfer to its FC orbit's periapsis, instead of its apoapsis. For each of the $N_\text{L}$ launches, the deployment procedure is as follows:
\begin{enumerate}
    \item $N_\text{pl}$ satellites launch to a LEO parking orbit, stowed in the payload bay of a launch vehicle. The launch vehicle upper stage (``shuttle'') is refueled in LEO.
    \item The shuttle executes burns to exit LEO and carry out a Hohmann transfer to a circular deployment orbit of radius $R_\text{D}$ around the Sun.
    \item From the circular deployment orbit, at regular time intervals each satellite executes a Hohmann transfer to the perihelion of its final elliptical FC orbit.
\end{enumerate}

The Periapsis Deployment procedure generally requires larger satellite insertion $\Delta V$s than the Apoapsis Deployment procedure, and always yields shorter constellation deployment times. Furthermore, some flower constellations admit periapsis insertion maneuvers that are both shorter in duration and require a smaller satellite insertion $\Delta V$ than the Apoapsis Deployment, motivating separate analysis of the Periapsis Deployment strategy.

\subsubsection[DV Analytical Expression]{$\Delta V$ Analytical Expression}

Since the shuttle transfer procedure is unchanged from the Apoapsis Deployment procedure, the Periapsis Deployment strategy has the same shuttle $\Delta V$ requirements, with $\Delta V_\text{PE}^\text{shuttle} = \Delta V_\text{AD}^\text{shuttle}$, where $\Delta V_\text{AD}^\text{shuttle}$ is as defined in Equation (\ref{eq:shuttle_DV_apoapsis_deployment}).

The deployment $\Delta V$ of the satellites, $\Delta V_\text{PE}^\text{sat}$, is obtained similarly to Equation (\ref{eq:sat_DV_apoapsis_deployment}), accounting for the Hohmann transfer being to the elliptical orbit periapsis and not apoapsis:

\begin{equation}
\begin{aligned} \label{eq:sat_DV_periapsis_deployment} 
    \Delta V_\text{PE}^\text{sat} &= \| \sqrt{\frac{\mu_\text{sun}}{R_\text{D}}} \cdot \bigg(\sqrt{\frac{2 a_\text{F}(1-e_\text{F})}{R_\text{D}+a_\text{F}(1-e_\text{F})}}-1 \bigg) \| \ + \\
    & \| \sqrt{\frac{\mu_\text{sun}}{a_\text{F}}} \cdot \bigg(\sqrt{\frac{2}{1-e_\text{F}}-\frac{2a_\text{F}}{R_\text{D}+a_\text{F}(1-e_\text{F})}} - \sqrt{\frac{2}{1-e_\text{F}} -1} \bigg) \|
\end{aligned}
\end{equation}

\subsubsection{Deployment Time Analytical Expression}

Similarly to the Apoapsis Deployment strategy, the total flower constellation deployment time using the Periapsis Deployment strategy, $t_\text{deployment}^\text{PE}$, is as follows:

\begin{equation} \label{eq:PE_TOD}
    t_\text{deployment}^\text{PE} = t_\text{transfer}^\text{shuttle} + \Delta t_\text{between}^\text{satellites} \cdot (N_\text{sats}-1) + t_\text{transfer}^\text{satellite}
\end{equation}
\\
where $\Delta t_\text{between}^\text{satellites}$ is as defined previously in Equation (\ref{eq:interval_between_sat_deployments}), and the shuttle transfer duration, $t_\text{transfer}^\text{shuttle}$, is the same as in the Apoapsis Deployment strategy, presented in Equation (\ref{eq:shuttle_transfer_duration_AD}). We present the satellite transfer orbit duration in the Periapsis Deployment case, $t_\text{transfer}^\text{satellite}$, in the equation below:

\begin{equation} \label{eq:sat_transfer_duration_PE}
    t_\text{transfer}^\text{satellite} = \pi \sqrt{\frac{\big((R_\text{D}+a_\text{F}(1-e_\text{F}))/2\big)^3}{\mu_\text{sun}}} = \pi \sqrt{\frac{\big(\frac{a_\text{F}}{2}((N_M/N_\omega)^{2/3}+1-e_\text{F})\big)^3}{\mu_\text{sun}}}
\end{equation}

\subsection{Direct Deployment}

\subsubsection{Deployment Procedure}

\begin{figure} [h!]
    \centering
    \includegraphics[width=0.99\linewidth]{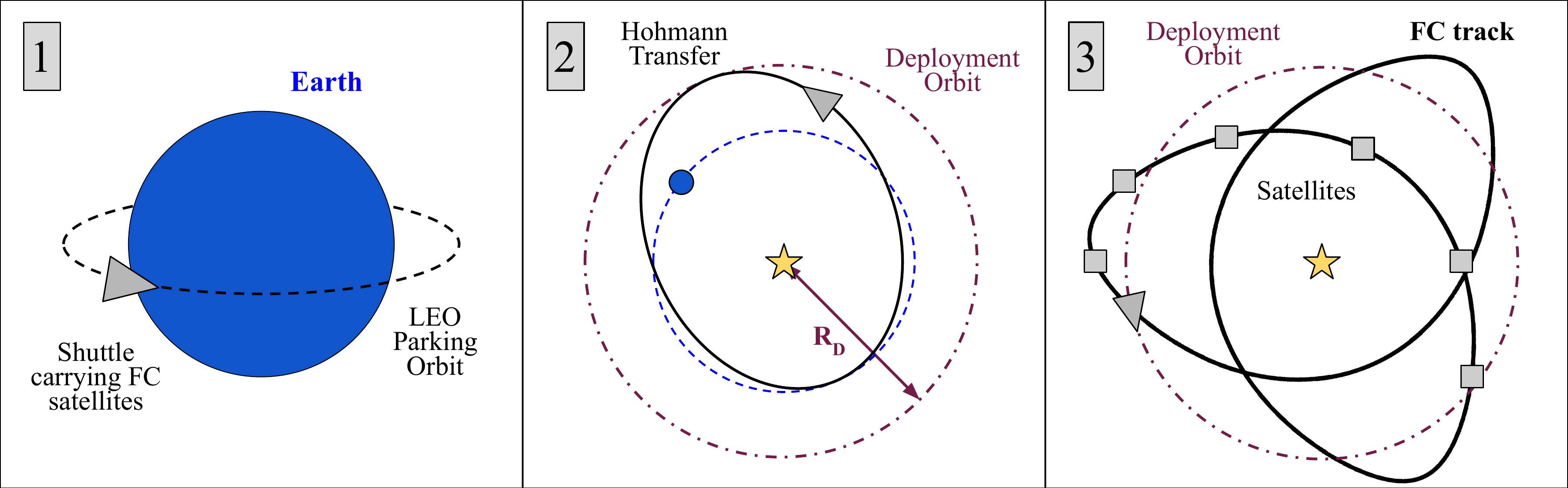}
    \caption{Diagram illustrating the 3 phases of each of the $N_\text{L}$ shuttle deployment sequences of the Direct Deployment strategy. To insert into their final FC orbits, satellites execute a single burn at the intersection of the FC relative orbit and the shuttle deployment orbit at regular time intervals.}
    \label{fig:DD_deployment_diagram}
\end{figure}

Finally, in the Direct Deployment strategy, each satellite inserts directly, with a single burn, into its final flower constellation orbits. For each of the $N_\text{L}$ launches, the deployment procedure is summarized below, and represented in Figure \ref{fig:DD_deployment_diagram}.
\begin{enumerate}
    \item $N_\text{pl}$ satellites launch to a LEO parking orbit, stowed in the payload bay of a launch vehicle. The launch vehicle upper stage (``shuttle'') is refueled in LEO.
    \item The shuttle executes burns to exit LEO and carry out a Hohmann transfer to a circular deployment orbit of radius $R_\text{D}$ around the Sun.
    \item From the circular deployment orbit, each satellite executes a single burn at the intersection of the circular deployment orbit and its final elliptical FC orbit, inserting directly into the flower constellation.
\end{enumerate}

\subsubsection{Feasibility of Direct Deployment}

Similarly to the Apoapsis and Periapsis Deployment procedures, the Direct Deployment strategy is only feasible for positive values of the $N_M$ parameter.

Additionally, for the Direct Deployment strategy to be feasible, there must exist an intersection between the circular deployment orbit of radius $R_\text{D}$ and the flower constellation elliptical orbits of semi-major axis $a_\text{F}$ and eccentricity $e_\text{F}$. Geometrically, the deployment radius must lie between the FC orbits' perihelion and aphelion distances, inclusive. We simplify these constraints and present them below in terms of the flower constellation's orbital and spacing parameters:

\begin{equation} \label{eq:feasibility_bounds_DD}
    1-e_\text{F} \leq (N_M/N_\omega)^{2/3} \leq 1+e_\text{F}
\end{equation}

Furthermore, the flower constellation uses elliptical orbits, so $0 < e_\text{F} < 1$. This places an upper bound on the ratio of mean anomaly and AOP spacings, $N_M/N_\omega < \sqrt{8} \approx 2.83$, of the flower constellations that can be deployed using the Direct Deployment strategy.

\subsubsection[DV Analytical Expression]{$\Delta V$ Analytical Expression}

In the Direct Deployment strategy, the launch vehicle upper stage enters the same circular deployment orbit of radius $R_\text{D}$ as in the AD and PE strategies. The shuttle therefore incurs the same $\Delta V$ as in Apoapsis Deployment, $\Delta V_\text{DD}^\text{shuttle} = \Delta V_\text{AD}^\text{shuttle}$, given by Equation~(\ref{eq:shuttle_DV_apoapsis_deployment}).

For FC parameters satisfying the feasibility constraints in Equation~(\ref{eq:feasibility_bounds_DD}), we compute the satellite insertion $\Delta V$ at the intersection of the circular deployment orbit and the target FC orbit. At the intersection, the satellite's velocity on the deployment orbit is purely tangential, with speed $v_\text{D}=\sqrt{\mu_\text{sun}/R_\text{D}}$. Denoting the speed on the target orbit by $v_\text{F}$ and its tangential component by $v_{\text{F},t}$, we obtain the squared magnitude of the insertion impulse,
\begin{equation}
    \left(\Delta V_\text{DD}^\text{sat}\right)^2
    = \left\|\vec{v}_\text{F}-\vec{v}_\text{D}\right\|^2
    = v_\text{F}^2 + v_\text{D}^2 - 2 v_\text{D} v_{\text{F},t}
\end{equation}
The vis-viva equation and conservation of specific angular momentum give
\begin{equation}
    v_\text{F}^2
    = \mu_\text{sun} \left(\frac{2}{R_\text{D}}-\frac{1}{a_\text{F}}\right),
    \qquad
    v_{\text{F},t}
    = \frac{\sqrt{\mu_\text{sun} a_\text{F}(1-e_\text{F}^2)}}{R_\text{D}}
\end{equation}
Substituting these expressions and the deployment radius
$R_\text{D}=a_\text{F}(N_M/N_\omega)^{2/3}$ from Equation~(\ref{eq:R_D}), we obtain
\begin{equation}
    \Delta V_\text{DD}^\text{sat} =
    \sqrt{\frac{\mu_\text{sun}}{a_\text{F}}} \cdot
    \sqrt{
        3\left(\frac{N_\omega}{N_M}\right)^{2/3}
        - 1
        - 2\frac{N_\omega}{N_M}\sqrt{1-e_\text{F}^2}}
    \label{eq:satellite_DV_direct_deployment}
\end{equation}
When the orbits intersect at two points, both intersections yield the same insertion $\Delta V$. The target orbit has the same speed and tangential velocity component at both points, while its radial velocity component changes sign.

For $(N_\omega,N_M)=(1,1)$, Equation~(\ref{eq:satellite_DV_direct_deployment}) reduces to the previously derived expression for heliocentric mutually orbiting groups \cite{penot_heliocentric_2025}. At the upper feasibility bound, $(N_M/N_\omega)^{2/3}=1+e_\text{F}$, the deployment circle is tangent to the target orbit at aphelion, and Direct Deployment has the same satellite deployment $\Delta V$ as Apoapsis Deployment. At the lower bound, $(N_M/N_\omega)^{2/3}=1-e_\text{F}$, tangency occurs at perihelion, and Direct Deployment has the same satellite deployment $\Delta V$ as Periapsis Deployment.

\begin{figure}[h!]
    \centering
    \includegraphics[width=0.85\linewidth]{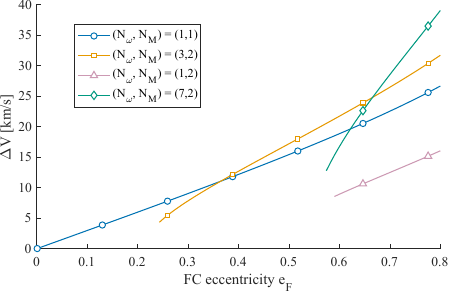}
    \caption{Direct Deployment satellite insertion $\Delta V$ as a function of FC eccentricity $e_\text{F}$ for representative spacing ratios $N_M/N_\omega$ at $a_\text{F}=1$~AU. Each curve spans the eccentricities for which Direct Deployment is feasible.}
    \label{fig:DirectDeployment_exampleSatDVs}
\end{figure}

Figure~\ref{fig:DirectDeployment_exampleSatDVs} shows the Direct Deployment satellite insertion $\Delta V$ as a function of FC eccentricity for several spacing ratios. Each curve begins at the minimum eccentricity for which the deployment circle intersects the target orbit, $e_\text{F}=\left|(N_M/N_\omega)^{2/3}-1\right|$. For a fixed feasible spacing ratio, the insertion $\Delta V$ increases with eccentricity. At fixed $e_\text{F}$ and $N_M/N_\omega$, the satellite insertion $\Delta V$ scales as $a_\text{F}^{-1/2}$, so the curves in Figure~\ref{fig:DirectDeployment_exampleSatDVs} can be rescaled to any FC semi-major axis.

\subsubsection{Deployment Time Analytical Expression}

Each satellite inserts into its final FC orbit with a single impulsive maneuver. The shuttle transfer duration and the time interval between successive satellite deployments are the same as for Apoapsis Deployment. The total Direct Deployment constellation deployment duration is therefore:

\begin{equation} \label{eq:DD_TOD}
    t_\text{deployment}^\text{DD} = t_\text{transfer}^\text{shuttle} + \Delta t_\text{between}^\text{satellites} \cdot (N_\text{sats}-1)
\end{equation}
\\
where the shuttle transfer duration $t_\text{transfer}^\text{shuttle}$ is defined in Equation (\ref{eq:shuttle_transfer_duration_AD}) and the interval between satellite deployments $\Delta t_\text{between}^\text{satellites}$ is as defined in Equation (\ref{eq:interval_between_sat_deployments}).

\section{Flower Constellation Deployment Scenario}

\subsection{Assumptions and Methodology}

To quantitatively compare the deployment strategies developed in Section \ref{sec:deployment_strategies}, we model a full deployment scenario with a representative launch vehicle and satellite propulsion systems. 

Due to its large payload capacity to LEO, in-orbit refueling, and reusability, we select SpaceX's Starship as our representative launch vehicle. As in previous work on the deployment of Mutually Orbiting Groups (corresponding to planar flower constellations with $(N_\omega, N_M) = $~(1,1)), we use the performance characteristics of Starship Block III, presented in Table \ref{tab:Starship_performance_metrics} \cite{penot_heliocentric_2025}.

\begin{table} [h!]
\renewcommand{\arraystretch}{1.3}
    \centering
    \caption[Starship Performance Metrics]{Starship Performance Metrics \cite{ArsTechnica,SpaceX_website}}
    \begin{tabular}{|c | r | r | r|}
    \hline
    Starship Metrics & Block I & Block II & Block III \\
    \hline
    Payload to LEO (t) & N/A & 100 & 200 \\
    Propellant Load (t) & 1200 & 1500 & 2300 \\
    Dry Mass (t) & 100 & 116 & 160 \\
    \hline
    \end{tabular}
    \label{tab:Starship_performance_metrics}
\end{table}

Additionally, for all of the shuttle's propulsive maneuvers outside of the Earth's atmosphere we use the specific impulse ($I_\text{sp}$) of Starship's Raptor vacuum thruster: 382~s in vacuum \cite{EM_makingHumans}.
Finally, as in our previous work, for the satellites' onboard propulsion systems we choose a specific impulse of 300~s. This $I_\text{sp}$ corresponds to a typical specific impulse of the main propulsion system of an interplanetary spacecraft, such as Galileo's 400~N monomethylhydrazine and nitrogen tetroxide main engine \cite{barber_final_1997}.

We assume that the deployment scenario commences with the Starship upper stage, fully refueled, in a LEO parking orbit of altitude $z_\text{LEO} = $~200~km.

For any given deployment scenario, we first obtain the upper stage payload mass, $m_\text{payload}$, from the equations below. We then compute the payload mass permitted by the shuttle’s $\Delta V$ requirement and limit the result to the interval $[0,m_\text{payload}^{\max}]$.
\begin{equation}
\begin{aligned}
m_\text{payload}^{\Delta V}
&= \frac{m_\text{prop}^\text{shuttle}}
{\exp\!\big(\Delta V_\text{deployment}^\text{shuttle}/(I_\text{sp}g_0)\big)-1}
- m_\text{dry}^\text{shuttle}, \\
m_\text{payload}
&= \min\!\left\{m_\text{payload}^{\max},
\max\!\left\{0, m_\text{payload}^{\Delta V}\right\}\right\}.
\end{aligned}
\end{equation}
where $I_\text{sp}$ is the specific impulse of the shuttle's propulsion system, $m_\text{prop}^\text{shuttle}$ is the shuttle's propellant mass, $m_\text{dry}^\text{shuttle}$ is the shuttle's dry mass, and $m_\text{payload}^{\max}$ is the maximum payload that the launch vehicle and shuttle can carry to the LEO parking orbit.

For the Phasing Deployment strategy, we obtain the flower constellation satellite dry mass, $m^\text{sat}_\text{dry}$, from $m_\text{payload}$ and the set of satellite $\Delta V$s, using Equation (\ref{eq:mass_per_sat_PD}).

For the AD, PE, and DD strategies, we have the following equation for the mass of each satellite inserted into its final FC orbit:
\begin{equation} \label{eq:msatdry_allOtherScenarios}
    m^\text{sat}_\text{dry} = \frac{m_\text{payload}}{N_\text{pl}} \cdot \exp{(\frac{-\Delta V^\text{sat}_\text{deployment}}{I_\text{sp}g_0})}
\end{equation}

\subsection{Results}

We present representative results of the flower constellation deployment scenario in the figures below. Figures \ref{fig:SatMass_HeatMap_PD}-\ref{fig:SatMass_HeatMap_DD} plot the satellite dry mass and total constellation deployment time associated with each deployment strategy as a function of FC semi-major axis $a_\text{F}$ and eccentricity $e_\text{F}$, for an example flower constellation, $(N_\omega, N_M)=$~(3,2).

\begin{figure} [h!]
    \centering
    \includegraphics[width=0.49\linewidth]{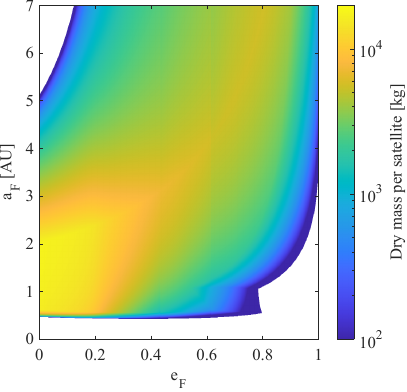}
    \hfill
    \includegraphics[width=0.49\linewidth]{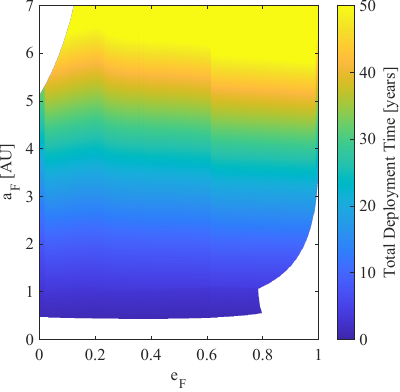}
    \caption{Satellite dry mass and total FC deployment time using the Phasing Deployment strategy. Results obtained for $(N_\omega, N_M)=(3,2)$, $N_\text{pl} =$~10, $N_\text{L} =$~10, and $f =$~1. White denotes deployment infeasibility.}
    \label{fig:SatMass_HeatMap_PD}
\end{figure}
\begin{figure} [h!]
    \centering
    \includegraphics[width=0.49\linewidth]{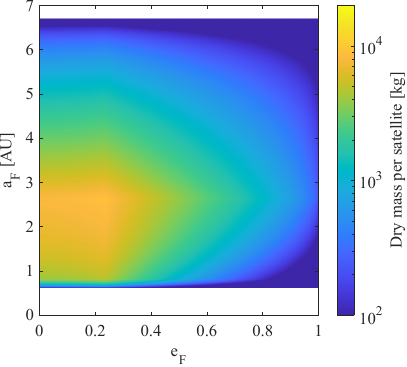}
    \hfill
    \includegraphics[width=0.49\linewidth]{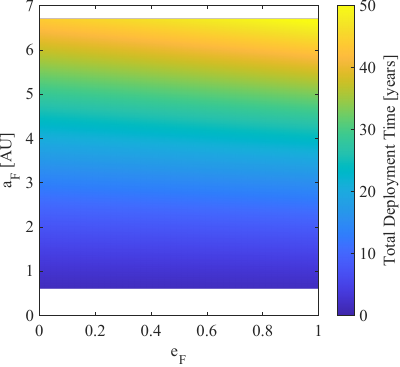}
    \caption{Satellite dry mass and total FC deployment time using the Apoapsis Deployment strategy. Results obtained for $(N_\omega, N_M)=(3,2)$, $N_\text{pl} =$~10, $N_\text{L} =$~10, and $f =$~1. White denotes deployment infeasibility.}
    \label{fig:SatMass_HeatMap_AD}
\end{figure}
\begin{figure} [h!]
    \centering
    \includegraphics[width=0.49\linewidth]{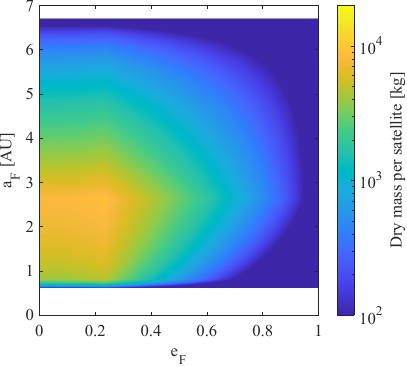}
    \hfill
    \includegraphics[width=0.49\linewidth]{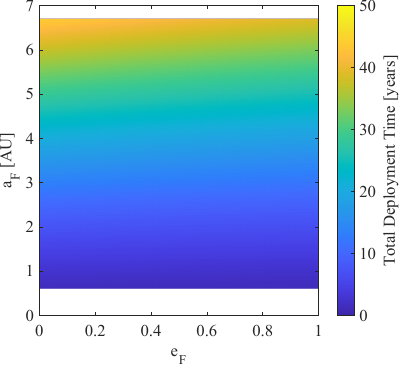}
    \caption{Satellite dry mass and total FC deployment time using the Periapsis Deployment strategy. Results obtained for $(N_\omega, N_M)=(3,2)$, $N_\text{pl} =$~10, $N_\text{L} =$~10, and $f =$~1. White denotes deployment infeasibility.}
    \label{fig:SatMass_HeatMap_PE}
\end{figure}
\begin{figure} [h!]
    \centering
    \includegraphics[width=0.49\linewidth]{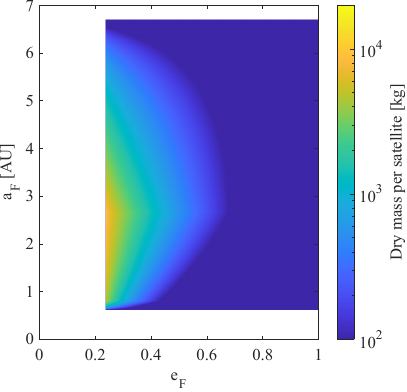}
    \hfill
    \includegraphics[width=0.49\linewidth]{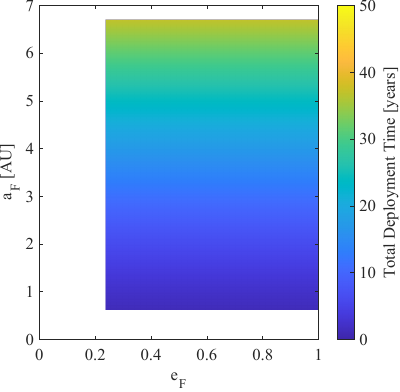}
    \caption{Satellite dry mass and total FC deployment time using the Direct Deployment strategy. Results obtained for $(N_\omega, N_M)=(3,2)$, $N_\text{pl} =$~10, $N_\text{L} =$~10, and $f =$~1. White denotes deployment infeasibility.}
    \label{fig:SatMass_HeatMap_DD}
\end{figure}

\begin{figure} [h!]
    \centering
    \includegraphics[width=0.95\linewidth]{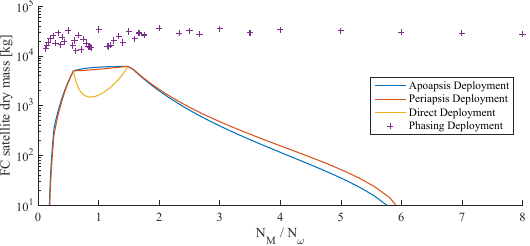}
    \caption{FC satellite dry mass as a function of FC spacing parameter ratio $N_M /N_\omega \in [\frac{1}{8}, 8]$ for all four deployment strategies. The AD, PE, and DD curves are continuous over $N_M /N_\omega$, but the PD procedure results correspond to individual flower constellations, with integer FC spacing parameter pairs $(N_\omega , N_M)~\in~\{1, 2, ..., 8\}^2$. $a_\text{F}=$~1.5~AU, $e_\text{F}=$~0.3, $f=$~1, $N_\text{pl}=$~10, and $N_\text{L}=$~10.}
    \label{fig:longitudinal_view_SatMs}
\end{figure}

\begin{figure} [h!]
    \centering
    \includegraphics[width=0.95\linewidth]{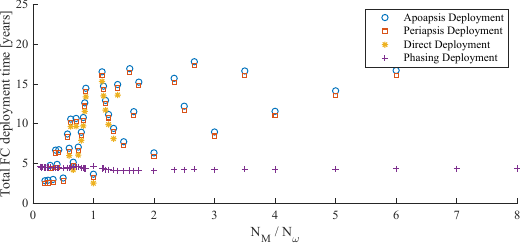}
    \caption{Total constellation deployment time as a function of FC spacing parameter ratio $N_M /N_\omega \in [\frac{1}{8}, 8]$ for all four deployment strategies. Each set of vertically-aligned data points corresponds to an individual flower constellation, with integer FC spacing parameter pairs $(N_\omega , N_M)~\in~\{1, 2, ..., 8\}^2$. $a_\text{F}=$~1.5~AU, $e_\text{F}=$~0.3, $f=$~1, $N_\text{pl}=$~10, and $N_\text{L}=$~10.}
    \label{fig:longitudinal_view_TODs}
\end{figure}

\begin{figure} [h!]
    \centering
    \includegraphics[width=0.9\linewidth]{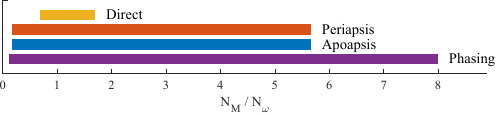}
    \caption{Range of feasible FC spacing parameter ratios, $N_M /N_\omega$, for all four deployment strategies. $N_M /N_\omega \in [\frac{1}{8}, 8]$, $a_\text{F}=$~1.5~AU, $e_\text{F}=$~0.3, $f=$~1, $N_\text{pl}=$~10, and $N_\text{L}=$~10.}
    \label{fig:feasibility_bars}
\end{figure}

Meanwhile, the FC satellite dry mass depends only on the ratio of FC spacing parameters, $N_M/N_\omega$, not the actual integer values of $(N_\omega, N_M)$, for the AD, PE, and DD procedures. We plot satellite dry mass as a function of $N_M/N_\omega$ for those deployment strategies, along with some data points corresponding to specific $(N_\omega, N_M)$ values for the PD strategy, in Figure \ref{fig:longitudinal_view_SatMs}. For the same FC and launch parameters, we plot the corresponding deployment times associated with each deployment strategy in Figure \ref{fig:longitudinal_view_TODs}. We summarize the range of FC spacing parameter ratios $N_M/N_\omega$ over which each deployment strategy is feasible, still for the same flower constellation, in Figure \ref{fig:feasibility_bars}.

\begin{figure} [ht!]
    \centering
    \begin{subfigure}[t]{0.48\textwidth}
        \centering
        \includegraphics[width=\linewidth]{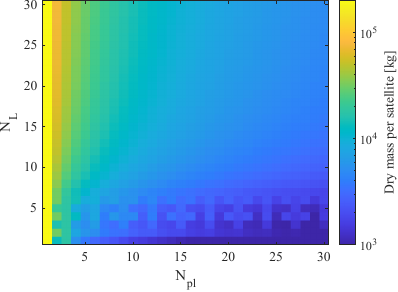}
        \caption{Satellite dry mass $m_\text{dry}^\text{sat}$ deployable using Phasing Deployment.}
        \label{fig:NLvsNpl_results_a}
    \end{subfigure}
    \hfill 
    \begin{subfigure}[t]{0.495\textwidth}
        \centering
        \includegraphics[width=\linewidth]{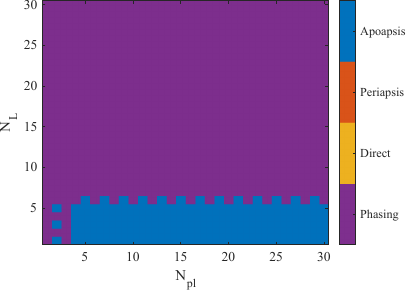}
        \caption{Deployment strategy yielding the greatest dry mass per satellite.}
        \label{fig:NLvsNpl_results_b}
    \end{subfigure}
    \caption{Effect of the number of launches $N_\text{L}$ and number of satellites per launch $N_\text{pl}$ on deployable satellite dry mass $m_\text{dry}^\text{sat}$. Results obtained for $(N_\omega, N_M)=(3,2)$, $a_\text{F}=$~1.5~AU, $e_\text{F}=$~0.3, and $f=$~1.}
    \label{fig:NLvsNpl_results}
\end{figure}

Finally, we plot FC satellite dry mass as a function of launch parameters $N_\text{L}$ and $N_\text{pl}$ in Figure \ref{fig:NLvsNpl_results} for the Phasing Deployment procedure. We also include a plot representing the best deployment strategy over the same range of launch parameters.

\subsection{Discussion} 

Figures \ref{fig:SatMass_HeatMap_PD}-\ref{fig:SatMass_HeatMap_DD} plot the satellite dry mass and total evaluated constellation deployment time associated with each deployment strategy as a function of FC semi-major axis $a_\text{F}$ and eccentricity $e_\text{F}$, for an example flower constellation. First, we notice that the AD, PE, and DD strategies can only deploy flower constellations for a fixed range of semi-major axes $a_\text{F}$, approximately $a_\text{F}~\in~[0.62, 6.70]$~AU. This fixed feasibility range stems from the limited $\Delta V$ available to the Starship shuttle to insert into those procedures' circular deployment orbits. Meanwhile, the Phasing Deployment procedure has a more complex feasibility region: for some eccentricities, it can deploy FCs of semi-major axes smaller than 0.62~AU, and far larger than 6.70~AU. For instance, the PD strategy can still deploy a dry mass of 5,800~kg per satellite for the same FC and launch parameters, with $e_\text{F} = 0.8$ and $a_\text{F} = 39.48$~AU, Pluto's semi-major axis. This feasibility difference stems from the shuttle inserting directly into the FC elliptical orbit, which is cheaper for some $e_\text{F}$ than transferring to a circular deployment orbit as in the other deployment strategies.

Meanwhile, the deployment time plots reveal that all deployment procedures' associated deployment times mainly depend on the flower constellation's semi-major axis $a_\text{F}$. We also observe a slight vertical discontinuity around $e_\text{F}=$~0.62 in the deployment time of the PD procedure in Figure \ref{fig:SatMass_HeatMap_PD}. This sudden jump in deployment time reveals a change in the selected tiling pattern of the $\Delta \phi_\text{F}$ assignment problem for PD at that flower constellation eccentricity value. We also observe a horizontal discontinuity at around $a_\text{F} = 1$ AU, this time stemming from the shuttle transferring to a different apside of its flower constellation elliptical orbit. 

In Figures \ref{fig:longitudinal_view_SatMs} and \ref{fig:longitudinal_view_TODs}, we instead analyze the impact of the FC spacing parameters, $N_M$ and $N_\omega$, on the final satellite dry mass and total constellation deployment time $t_\text{deployment}$. For these FC and launch parameters, it is clear from Figure \ref{fig:longitudinal_view_SatMs} that the PD procedure delivers larger satellite dry masses than the other three procedures for all considered $(N_\omega , N_M)~\in~\{1, 2, ..., 8\}^2$. Meanwhile, for $N_M/N_\omega > 1$, the PD strategy also has the shortest $t_\text{deployment}$, making Phasing Deployment the dominant deployment strategy for $N_M/N_\omega > 1$. For $N_M/N_\omega \leq 1$, some $(N_\omega , N_M)$ pairs are faster to deploy with Direct Deployment or Periapsis Deployment, most notably $(N_\omega , N_M)=$~(1,1), corresponding to the MOGs analyzed in previous work.

More generally, Figure \ref{fig:longitudinal_view_TODs} reveals the following trend in FC deployment times: whenever the relevant deployment strategies are feasible, $t_\text{deployment}^\text{AD} \geq t_\text{deployment}^\text{PE} \geq t_\text{deployment}^\text{DD}$. Meanwhile, $t_\text{deployment}^\text{PD}$ is mostly independent of $N_M/N_\omega$.

We plot the deployment feasibility of each scenario as a function of $N_M/N_\omega$ in Figure \ref{fig:feasibility_bars}. As is consistent with the geometric constraints described in Equation (\ref{eq:feasibility_bounds_DD}) and visible in Figure \ref{fig:SatMass_HeatMap_DD}, DD has the narrowest range of deployable $N_M/N_\omega$ values. Meanwhile, the AD and PE schemes have a wider feasible range of FC spacing parameters, but are still infeasible for very large or small $N_M/N_\omega$ ratios (since $R_\text{D} \propto (N_M/N_\omega)^\frac{2}{3}$). Finally, the PD strategy is feasible for all considered $(N_\omega , N_M)~\in~\{1, 2, ..., 8\}^2$, a consequence of the PD strategy's shuttle maneuvers being independent of the FC spacing parameters. 

With the results presented in Figures \ref{fig:SatMass_HeatMap_PD}-\ref{fig:feasibility_bars}, one might be tempted to conclude that the PD procedure dominates over the parameter range shown. However, in reality the satellite dry mass delivered by the PD strategy is highly sensitive to the flower constellation fraction $f$, as well as the deployment scenario's launch parameters, $N_\text{L}$ and $N_\text{pl}$, whereas the satellite dry mass delivered by the other deployment procedures is independent from $N_\text{L}$ and proportional to $1/N_\text{pl}$. Accordingly, we plot the Phasing Deployment $m^\text{sat}_\text{dry}$ as a function of $N_\text{L}$ and $N_\text{pl}$ in Figure \ref{fig:NLvsNpl_results}. We also include a plot indicating which deployment strategy yields the largest $m^\text{sat}_\text{dry}$ for each pair of launch parameters in Figure \ref{fig:NLvsNpl_results_b}.

For $N_\text{pl}=$~1, there is only one satellite per shuttle and thus no phasing maneuvers are required, yielding the maximal possible satellite dry mass, $m^\text{sat}_\text{dry} = m_\text{payload}$. More generally, the satellite dry mass is approximately inversely proportional to $N_\text{pl}$, as with the other deployment procedures. Additionally, Figure \ref{fig:NLvsNpl_results_a} displays a repeating pattern for small $N_\text{L}$; this repeating structure at small $N_\text{L}$ reflects the dependence of available tilings on the factorizations of $N_\text{L}$ and $N_\text{pl}$.

Overall, Figure \ref{fig:NLvsNpl_results_a} reveals the Phasing Deployment satellite dry masses' dependence on $N_\text{L}$: as $N_\text{L}$ decreases, satellites have to execute larger FC phase change maneuvers, reducing satellite dry mass. This leads to a range of small $N_\text{L}$ where Phasing Deployment is not the fuel-optimal deployment strategy, as seen in Figure \ref{fig:NLvsNpl_results_b}.

\section{Future Work}

This work pertains to the deployment and phasing of heliocentric, planar flower constellations. We make several assumptions, including the use of impulsive maneuvers, two-body gravitational dynamics, and the exclusion of other perturbations like solar radiation pressure. While these assumptions are appropriate for the design and analysis of FC deployment and phasing strategies, several extensions are natural.

First, future work will extend the methods developed in this paper to other variations of heliocentric flower constellations, such as inclined flower constellations, flower constellations subject to third-body perturbations, or variable-eccentricity flower constellations. 

Furthermore, future work may expand the design space of FC phasing and deployment strategies to include different types of maneuvers, such as low-thrust maneuvers, additional deep space maneuvers (DSMs), or planetary gravity assists. While this would greatly expand the dimension of the optimization problem, such maneuvers may yield appreciable decreases in deployment time or increases in deployable mass per satellite.

Finally, this work can be extended to include additional operational constraints and mission phases. For instance, variations of the FC deployment strategies presented in this work could incorporate a return of the shuttle to Earth, enabling full reuse of the shuttle at the cost of a larger total shuttle $\Delta V$. Additionally, the FC phasing maneuvers developed here can be incorporated into a broader optimization framework for designing the full or partial reconfiguration of a heliocentric flower constellation.

\section{Conclusions}

This work pertains to the deployment and phasing of heliocentric planar flower constellations, a family of constellations with applications to interplanetary communications and distributed astrophysics observatories. We developed a set of heliocentric planar flower constellation parameters, as a function of which we derived all subsequent results. We numerically optimized two-burn phasing maneuvers to minimize their required $\Delta V$, and solved the mixed-integer optimization assignment problem that emerges when deploying flower constellations using these phasing maneuvers. We also proposed and analyzed three additional flower constellation deployment methodologies: Apoapsis Deployment, Periapsis Deployment, and Direct Deployment. Finally, we modeled a full deployment scenario using SpaceX's Starship launch vehicle and representative satellite propulsion performance parameters, assessing the dry mass per satellite deployed and the total constellation deployment time for a range of flower constellation semi-major axes, eccentricities, and spacing parameters.

Our results show that the deployable satellite dry mass and total constellation deployment time are sensitive to the selected deployment strategy, flower constellation parameters, and deployment parameters. For large constellations, deployed with a large number of launches $N_\text{L}$, the Phasing Deployment strategy dominates, maximizing satellite dry mass and minimizing total deployment time for most flower constellations. When $N_\text{L}$ is small, however, other strategies deliver more dry mass to the final constellation, notably the Apoapsis and Periapsis Deployment strategies. Regardless of the flower constellation and launch parameters, the three non-phasing insertion methodologies' total constellation deployment times are, in decreasing order, obtained by the Apoapsis, Periapsis, and Direct Deployment strategies. Finally, regarding deployment feasibility, Direct Deployment is feasible for the narrowest range of flower constellations, followed by Periapsis and Apoapsis Deployment, and finally by Phasing Deployment.

This work empowers the designers of eventual planar heliocentric flower constellations to select the deployment approach that best suits their design objectives, assessing deployment feasibility, deployable satellite dry mass, and total deployment time, for any planar heliocentric flower constellation. More broadly, we have shown that planar flower constellations of varying size and shape are feasible to deploy and reconfigure anywhere in the solar system between the orbits of Mercury and Jupiter. Such flower constellations directly enable a wide range of distributed heliocentric infrastructure, from interplanetary communications constellations to distributed astrophysics observatories, laying the groundwork for further human exploration of the solar system, and observation of the universe we call home.

\section*{Acknowledgments}
The NASA University Leadership Initiative (grant \#80NSSC25M7102) and NASA grant \#80NSSC23M0220 provided funds to assist the authors with their research, but this article solely reflects the opinions and conclusions of its authors and not any NASA entity. J. Pénot was also supported in part by the National Science Foundation Graduate Research Fellowship under Grant No. 2024377105. Any opinions, findings, conclusions, or recommendations expressed in this material are those of the authors and do not necessarily reflect the views of the National Science Foundation.

\section*{Statements and Declarations}

\subsection*{Author contributions}

J.P. developed the methodology and software, performed the analysis, prepared the figures, and wrote the original manuscript. H.B. supervised the research and reviewed and edited the manuscript.

\subsection*{Competing interests}

The authors have no relevant financial or non-financial interests to disclose.

\subsection*{Data availability}

The numerical data supporting the results of this study are available from the corresponding authors upon reasonable request.

\clearpage
\newpage
\begin{appendices}

\section{Flower Constellation Relative Orbit Examples}\label{sec:FC_outlines_apdx}

\begin{figure} [h!]
    \centering

    \begin{subfigure}{0.32\textwidth}
        \centering
        \includegraphics[width=\linewidth]{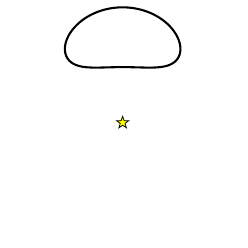}
        \caption{$(N_\omega, N_M) = $~(1,1)}
    \end{subfigure}\hfill
    \begin{subfigure}{0.32\textwidth}
        \centering
        \includegraphics[width=\linewidth]{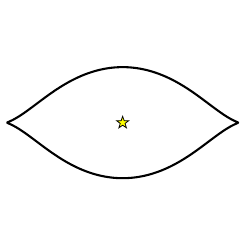}
        \caption{$(N_\omega, N_M) = $~(1,2)}
    \end{subfigure}\hfill
    \begin{subfigure}{0.32\textwidth}
        \centering
        \includegraphics[width=\linewidth]{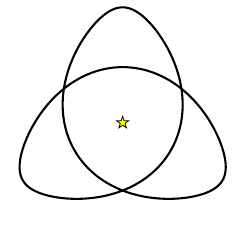}
        \caption{$(N_\omega, N_M) = $~(1,3)}
    \end{subfigure}

    \begin{subfigure}{0.32\textwidth}
        \centering
        \includegraphics[width=\linewidth]{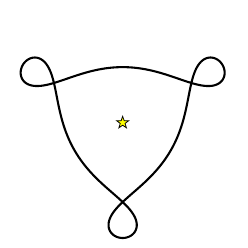}
        \caption{$(N_\omega, N_M) = $~(2,3)}
    \end{subfigure}\hfill
    \begin{subfigure}{0.32\textwidth}
        \centering
        \includegraphics[width=\linewidth]{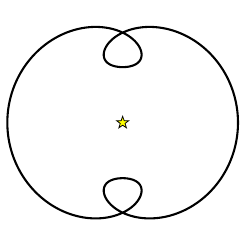}
        \caption{$(N_\omega, N_M) = $~(3,2)}
    \end{subfigure}\hfill
    \begin{subfigure}{0.32\textwidth}
        \centering
        \includegraphics[width=\linewidth]{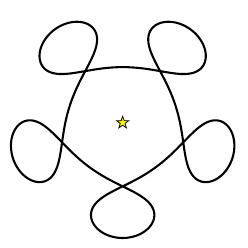}
        \caption{$(N_\omega, N_M) = $~(4,5)}
    \end{subfigure}

    \begin{subfigure}{0.32\textwidth}
        \centering
        \includegraphics[width=\linewidth]{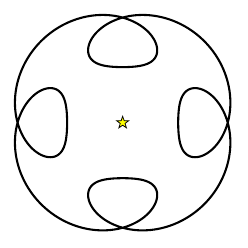}
        \caption{$(N_\omega, N_M) = $~(5,4)}
    \end{subfigure}\hfill
    \begin{subfigure}{0.32\textwidth}
        \centering
        \includegraphics[width=\linewidth]{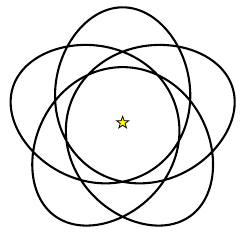}
        \caption{$(N_\omega, N_M) = $~(1,5)}
    \end{subfigure}\hfill
    \begin{subfigure}{0.32\textwidth}
        \centering
        \includegraphics[width=\linewidth]{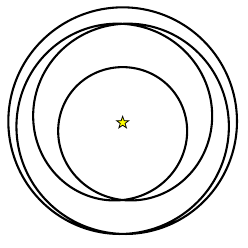}
        \caption{$(N_\omega, N_M) = $~(5,1)}
    \end{subfigure}

    \caption{Flower constellation relative orbit shape for a selection of $\omega$ and (positive) $M$ spacing parameters. $e_\text{F} = $ 0.35, $\omega_1 = \pi/2$, and $\theta_1^0 = 0$. Note that $(N_\omega, N_M) = $~(1,1) yields a Mutually Orbiting Group (MOG) \cite{penot_heliocentric_2025}.}
    \label{fig:FC_apdx_positiveNMs}
\end{figure}

\begin{figure} [h!]
    \centering

    \begin{subfigure}{0.32\textwidth}
        \centering
        \includegraphics[width=\linewidth]{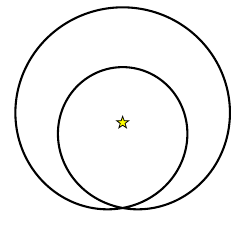}
        \caption{$(N_\omega, N_M) = $~(1,-1)}
    \end{subfigure}\hfill
    \begin{subfigure}{0.32\textwidth}
        \centering
        \includegraphics[width=\linewidth]{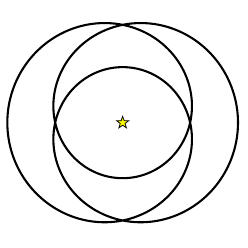}
        \caption{$(N_\omega, N_M) = $~(1,-2)}
    \end{subfigure}\hfill
    \begin{subfigure}{0.32\textwidth}
        \centering
        \includegraphics[width=\linewidth]{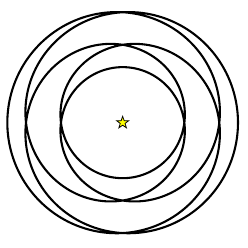}
        \caption{$(N_\omega, N_M) = $~(3,-2)}
    \end{subfigure}

    \caption{Flower constellation relative orbit shape for a selection of $\omega$ and (negative) $M$ spacing parameters. $e_\text{F} = $ 0.35, $\omega_1 = \pi/2$, and $\theta_1^0 = 0$.}
    \label{fig:FC_apdx_negativeNMs}
\end{figure}

\section{Phasing Deployment Optimization Example Solution}\label{sec:Phasing_deployment_sols_apdx}

\begin{figure} [h!]
    \centering
    \includegraphics[width=0.95\linewidth]{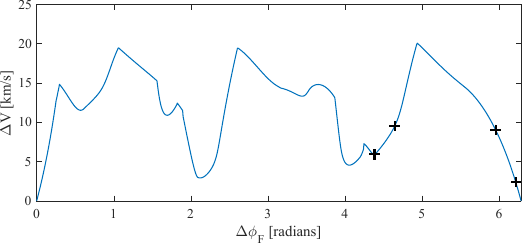}
    \caption{Phasing $\Delta V$ as a function of FC phase $\Delta\phi_\text{F}$ for a flower constellation with $N_\omega =$~3, $N_M=$~-2, $a_\text{F}=$~1~AU, and $e_\text{F}=$~0.5. Points plotted correspond to the $\Delta\phi_\text{F}$ assignments selected by the optimization procedure described in Section \ref{sec:phasing_deployment_methodology}, for $f=$~0.5, $N_\text{L}=$~3, and $N_\text{pl}=$~4.}
    \label{fig:PhasingDeployment_Methodology_Plot1}
\end{figure}

\begin{figure} [h!]
    \centering
    \includegraphics[width=0.95\linewidth]{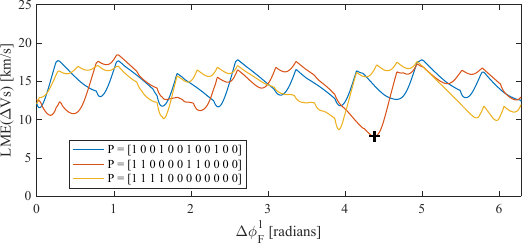}
    \caption{LME($\Delta V$) as a function of the base phase offset $\Delta\phi_\text{F}^1$, for all valid patterns for $f=$~0.5, $N_\text{L}=$~3, and $N_\text{pl}=$~4, for a flower constellation with $N_\omega =$~3, $N_M=$~-2, $a_\text{F}=$~1~AU, and $e_\text{F}=$~0.5. The marker identifies the lowest LME across the candidate patterns and base phase offsets, as selected by the optimization procedure described in Section \ref{sec:phasing_deployment_methodology}.}
    \label{fig:PhasingDeployment_Methodology_Plot2}
\end{figure}

\end{appendices}

\clearpage
\bibliography{references}  

\end{document}